\pdfoutput=1
\PassOptionsToPackage{hyphens}{url}
\documentclass[aps,prl,reprint,floatfix,amsmath,amssymb,nofootinbib,preprintnumbers]{revtex4-2}
\usepackage{amsthm}
\usepackage{graphicx}
\usepackage{tikz}
\definecolor{figBlue}{HTML}{257DE0}
\definecolor{figOrange}{HTML}{F47230}
\definecolor{figGray}{HTML}{7A7A7A}
\definecolor{figInk}{HTML}{191919}
\definecolor{figLight}{HTML}{C8C8C8}
\usepackage[colorlinks=true,linkcolor=blue,citecolor=blue,urlcolor=blue]{hyperref}
\newcommand{\U}{\textup{[U]}}
\newcommand{\C}{\textup{[C]}}
\newcommand{\GHZ}{\langle S\rangle}
\newcommand{\Ac}{\mathcal{A}}
\newcommand{\Wc}{\mathcal{W}}
\newcommand{\relint}{\mathrm{relint}\,}

\newtheoremstyle{tagged}{\topsep}{\topsep}{\itshape}{}{\bfseries}{.}{ }{\thmname{#1}\thmnumber{ #2}\thmnote{ {\normalfont #3}}}
\theoremstyle{tagged}
\newtheorem{theorem}{Theorem}
\newtheorem{proposition}[theorem]{Proposition}
\newtheorem{corollary}[theorem]{Corollary}
\newtheorem{lemma}[theorem]{Lemma}

\begin{document}
\preprint{UQBAR-TH/2026-31415}
\title{Extremal action and the price of shared entanglement in tensor geometry}

\author{E.~Torrente-Luj\'an}
\affiliation{Departamento de F\'isica, Universidad de Murcia, Campus de Espinardo, E-30100 Murcia, Spain}

\date{December 31, 2026}

\begin{abstract}
Tensor geometry prices tensors by points of Strassen's asymptotic spectrum. We compare the price of a bit shared by $k$ sites (GHZ state) with the extremal action of Bell-pair networks yielding it by stochastic local operations. This action is the undirected Steiner cut relaxation, which relays do not lower. On three sites all prices attain it if and only if matrix multiplication has exponent 2, and 9/4 would give a relative gap of 1/9. If mean width is a price, a regular tetrahedron has an 8.8\% gap. Alternating sums of widths are known to give the 3D Regge action and zero in even dimensions.
\end{abstract}

\maketitle

\textit{Introduction.}---Action principles organize physics from geometric optics to gravity: a ray of light extremizes a sum of local costs, and a quantum amplitude sums the phases of such a cost over paths. Tensor geometry attaches to each tensor a cost of another kind called its price (the logarithm of a point of Strassen's asymptotic spectrum~\cite{Strassen1988,WigdersonZuiddam}), and each spectral point turns the bits shared by groups of sites into a geometry of distances and diversities on the sites~\cite{OpenAI2026a,Zhou2026,BryantTupper2026,Grenfell2026}. In the Euclidean geometry a Bell pair costs its length, and prices have been read as costs of quantum networks~\cite{Feng2026,Rao2026,Silva2026}, while alternating sums of prices give the Regge action of three-dimensional gravity~\cite{Silva2026}. We ask how far a price behaves as an action.

The question can be made precise. Strassen's duality in Eq.~\eqref{eq:strassen} below is a min--max duality of the max-flow/min-cut type and not a stationary-action principle, but a sharper comparison is available for one tensor: the bit shared by $k$ sites, which is the Greenberger--Horne--Zeilinger (GHZ) tensor. Its price is bounded from above by every network of Bell pairs that produces it, as a difference of potentials is bounded by the action of a path. The best of these bounds is the least action of a network, and by linear programming duality it is also the largest value of a packing of cuts. We call this common value the extremal action of the shared bit. We ask when the price attains it.

Our results are labeled by their status: \U\ unconditional and \C\ conditional on the tensor-geometry preprints, in particular on the hypothesis (H) that the Euclidean mean-width diversity is spectral~\cite{OpenAI2026a,BryantTupper2026}. The repository of Ref.~\cite{OpenAI2026a} states (H) in every finite dimension and $\omega=9/4$, both over every field, as theorems of the proof assistant Lean, whose proofs we have not compiled (Sec.~\ref{sm:scripts}).

First, the extremal action is the value of the undirected cut relaxation of the Steiner tree problem, because the smallest cut of a network of Bell pairs is saturated by asymptotic restriction~\cite{VranaChristandl2017}, and relays never lower it~\cite{GoemansBertsimas1993} \U. Under local operations and classical communication (LOCC) and without relays it becomes the minimum spanning tree~\cite{Su2026}. Second, on three sites every spectral point prices the shared bit at its extremal action if and only if the exponent of matrix multiplication is $\omega=2$~\cite{BryantTupper2026} \U. The claimed value $\omega=9/4$ gives a relative gap of $1/9$ \C. On four sites the Euclidean price of the regular tetrahedron lies inside the window left by the known bounds \C. Third, the alternating sum of the mean widths of the simplices of a triangulation, which are Euclidean prices under (H), is the Lipschitz--Killing curvature carried by its edges~\cite{CMS1984}. It gives the Regge action in three dimensions, as found by Silva~\cite{Silva2026}, the Lovelock action of order $(n-1)/2$ in the continuum limit for odd $n$, and zero in even dimensions \U.

We use physics here as a test bed. The four-site gap is a prediction of (H) that could be refuted by an inequality for all spectral points. Hypothesis (H) is not tested by the alternating sums, since Proposition~\ref{prop:alt} holds for mean widths whether or not they are prices.

\textit{Prices and actions.}---A spectral point $\phi$ is a real function on $k$-party tensors that is monotone under restriction, additive under direct sums, multiplicative under tensor products and normalized (equal to $r$ on the unit tensor of rank $r$)~\cite{Strassen1988}. Its price is $H_\phi=\log_2\phi$, and Strassen's theorem reads:
\begin{equation}
\log_2\tilde R(T)=\max_\phi H_\phi(T),\qquad \log_2\tilde Q(T)=\min_\phi H_\phi(T),
\label{eq:strassen}
\end{equation}
where $\tilde R$ and $\tilde Q$ are the asymptotic rank and subrank. The price of a Bell pair between the sites $x$ and $y$ is a distance $d_\phi(x,y)$ that obeys the triangle inequality by entanglement swapping and can vanish for $x\ne y$. The price of the bit shared by a set $S$ of sites, which is the tensor $\GHZ=\sum_{i=0,1}|i\rangle^{\otimes|S|}$, is a diversity $\delta_\phi(S)$~\cite{BryantTupper2026}. In the Euclidean geometry of Ref.~\cite[Thm.~1.1]{OpenAI2026a} this price is proportional to the mean width $W(S)$ \C. The factor is fixed here so that a segment has its length as width, and it cancels in every ratio below.

A network $N$ is a graph whose vertices are the sites of $S$ and relays, all placed in a metric space $(X,d)$, with $w_{pq}\ge0$ Bell pairs per copy on the edge $pq$. Its action is:
\begin{equation}
\Ac_d(N)=\sum_{pq}w_{pq}\,d(p,q).
\label{eq:action}
\end{equation}
The network produces $\GHZ$ if $n$ copies of $\GHZ$ are obtained from $n+o(n)$ copies of $N$ by restriction (linear maps at the sites and linear functionals at the relays), which is the asymptotic conversion by stochastic local operations and classical communication (SLOCC), with postselection, studied for networks in Refs.~\cite{VranaChristandl2017,Christandl2024}. Without relays a network is a tensor product of Bell pairs whose price is its action, and monotonicity gives~\cite[Sec.~2.2]{OpenAI2026a}:
\begin{equation}
\delta_\phi(S)\le\Ac_{d_\phi}(N)\quad\text{if $N$ produces }\GHZ.
\label{eq:calibration}
\end{equation}
Eq.~\eqref{eq:calibration} holds also with relays in any metric space that extends $d_\phi$, since relays can be removed without raising the action (Proposition~\ref{prop:least}(a) below) \U. Spectral points thus act as calibrations in the sense of Hamilton--Jacobi theory, and the extremal action of the shared bit is defined as:
\begin{equation}
\Ac_S=\inf\{\Ac_d(N):\ N\text{ produces }\GHZ\}.
\label{eq:leastaction}
\end{equation}
The dictionary goes further (Sec.~\ref{sm:conv} of the Supplemental Material~\cite{SM}): a relay on a geodesic is free as in Bellman's principle of optimality, and the largest price of a tensor with given local dimensions is a Fermat--Weber problem~\cite[Thm.~3.1]{OpenAI2026a} whose equilibrium condition plays the role of an Euler--Lagrange equation~\cite[Thm.~1.4]{Zhou2026} \C.

\textit{Extremal action of a shared bit.}---The extremal action is computed by a linear program and certified by its dual.

\begin{proposition}[\U]\label{prop:least}
Let $S$ be a finite set of at least two sites in a metric space $(X,d)$, with relays anywhere in $X$.
(a) A network produces $\GHZ$ if and only if every cut of its vertices that separates two sites is crossed by Bell pairs of total weight at least one. Hence $\Ac_S$ is the value of the undirected cut relaxation of the Steiner tree problem on $S$~\cite{AKR1995,GW1995}. It is attained without relays, and it depends only on the distances between the sites.
(b) $\Ac_S$ is also the largest value $\sum_Uy_U$ of a packing of cuts, which gives weights $y_U\ge0$ to the sets $U\subset S$ that separate two sites, with total weight at most $d(s,t)$ on the sets that separate $s$ and $t$. In particular, $\Ac_S\ge\sum_s r_s$ if $r_s\ge0$ and $r_s+r_t\le d(s,t)$ for all $s\ne t$ in $S$, and $\Ac_S\ge W(S)$ if $X$ is Euclidean.
(c) For the $k\ge2$ vertices of a regular simplex with unit edges $\Ac_S=k/2$, and with the center added $\Ac_S=(k-1)/2+\sqrt{(k-1)/2k}$. For points in convex position in a Euclidean plane, and for any three points of a metric space, $\Ac_S$ is half the perimeter $P$.
\end{proposition}

Necessity in (a) is proved with flattening ranks: across a cut that separates two sites, $\GHZ$ has rank two per copy, while the network has rank at most two to the power of the weight of the cut. For sufficiency we double the Bell pairs, which makes degrees even. Mader's splitting theorem~\cite{Mader1978} (Lemma~\ref{lem:mader}) then removes each relay by replacing pairs of edges $su,sv$ by $uv$, which is entanglement swapping and thus a restriction, while the edge connectivity between all other vertices is kept. The proof is completed by the theorem of Vrana and Christandl, by which a network of Bell pairs without relays yields GHZ states at the rate of its minimum cut~\cite{VranaChristandl2017} (Sec.~\ref{sm:proof}). The same splitting never raises the action, since $d(u,v)\le d(u,s)+d(s,v)$, which is the parsimonious property of the cut relaxation~\cite{GoemansBertsimas1993}.

\begin{figure}[t]
\centering
\resizebox{\columnwidth}{!}{\begin{tikzpicture}[x=1bp,y=1bp]
\useasboundingbox (0,0) rectangle (244.8,102.24);
\begin{scope}[shift={(22.848bp,39.6218bp)},x=37.0909bp,y=37.0909bp]
\filldraw[fill=figOrange,draw=figOrange,fill opacity=0.13,draw opacity=0.13,line width=0.6bp] (0,0) circle[radius=0.5];
\filldraw[fill=figOrange,draw=figOrange,fill opacity=0.13,draw opacity=0.13,line width=0.6bp] (1,0) circle[radius=0.5];
\filldraw[fill=figOrange,draw=figOrange,fill opacity=0.13,draw opacity=0.13,line width=0.6bp] (0.5,0.866) circle[radius=0.5];
\draw[draw=figGray,line width=0.9bp,line cap=butt,dash pattern=on 1.98bp off 1.44bp] (0,0) -- (0.5,0.2887);
\draw[draw=figGray,line width=0.9bp,line cap=butt,dash pattern=on 1.98bp off 1.44bp] (1,0) -- (0.5,0.2887);
\draw[draw=figGray,line width=0.9bp,line cap=butt,dash pattern=on 1.98bp off 1.44bp] (0.5,0.866) -- (0.5,0.2887);
\draw[draw=figBlue,line width=1.3bp,line cap=round] (0,0) -- (1,0);
\draw[draw=figBlue,line width=1.3bp,line cap=round] (1,0) -- (0.5,0.866);
\draw[draw=figBlue,line width=1.3bp,line cap=round] (0.5,0.866) -- (0,0);
\node[anchor=north,inner sep=0pt,scale=0.941,text=figInk] at (0.5,-0.12) {\footnotesize $\frac{1}{2}$};
\node[anchor=south,inner sep=0pt,scale=0.941,text=figInk] at (0.5,-0.78) {\footnotesize $\mathcal{A}=3/2$};
\filldraw[fill=white,draw=figGray,line width=0.8bp] (0.5,0.2887) circle[radius=1.5bp];
\fill[figInk] (0,0) circle[radius=2.2bp];
\fill[figInk] (1,0) circle[radius=2.2bp];
\fill[figInk] (0.5,0.866) circle[radius=2.2bp];
\end{scope}
\begin{scope}[shift={(122.4bp,47.1256bp)},x=49.9301bp,y=49.9301bp]
\draw[draw=figBlue,line width=1bp,line cap=round] (0.2333,0.4778) -- (0.4422,-0.4101);
\draw[draw=figBlue,line width=1bp,line cap=round] (0.2333,0.4778) -- (-0.4422,-0.2589);
\draw[draw=figBlue,line width=1bp,line cap=round] (0.2333,0.4778) -- (-0.2333,0.1912);
\draw[draw=figBlue,line width=1bp,line cap=round] (0.4422,-0.4101) -- (-0.4422,-0.2589);
\draw[draw=figBlue,line width=1bp,line cap=round] (0.4422,-0.4101) -- (-0.2333,0.1912);
\draw[draw=figBlue,line width=1bp,line cap=round] (-0.4422,-0.2589) -- (-0.2333,0.1912);
\node[anchor=center,inner sep=0pt,scale=0.941,text=black] at (0.4572,0.0458) {\footnotesize $\frac{1}{3}$};
\node[anchor=south,inner sep=0pt,scale=0.941,text=black] at (0,-0.66) {\footnotesize $\mathcal{A}=2$};
\fill[figInk] (0.2333,0.4778) circle[radius=2.2bp];
\fill[figInk] (0.4422,-0.4101) circle[radius=2.2bp];
\fill[figInk] (-0.4422,-0.2589) circle[radius=2.2bp];
\fill[figInk] (-0.2333,0.1912) circle[radius=2.2bp];
\end{scope}
\begin{scope}[shift={(203.4065bp,47.1256bp)},x=49.9301bp,y=49.9301bp]
\draw[draw=figLight,line width=0.6bp,line cap=rect] (0.2333,0.4778) -- (0.4422,-0.4101);
\draw[draw=figLight,line width=0.6bp,line cap=rect] (0.2333,0.4778) -- (-0.4422,-0.2589);
\draw[draw=figLight,line width=0.6bp,line cap=rect] (0.2333,0.4778) -- (-0.2333,0.1912);
\draw[draw=figLight,line width=0.6bp,line cap=rect] (0.4422,-0.4101) -- (-0.4422,-0.2589);
\draw[draw=figLight,line width=0.6bp,line cap=rect] (0.4422,-0.4101) -- (-0.2333,0.1912);
\draw[draw=figLight,line width=0.6bp,line cap=rect] (-0.4422,-0.2589) -- (-0.2333,0.1912);
\draw[draw=figBlue,line width=1.1bp,line cap=round] (0.3378,0.0339) -- (0,-0.3345);
\draw[draw=figBlue,line width=1.1bp,line cap=round] (0,-0.3345) -- (-0.1045,0.1094);
\draw[draw=figBlue,line width=1.1bp,line cap=round] (-0.1045,0.1094) -- (-0.3378,-0.0339);
\draw[draw=figBlue,line width=1.1bp,line cap=round] (-0.3378,-0.0339) -- (0.1045,-0.1094);
\draw[draw=figBlue,line width=1.1bp,line cap=round] (0.1045,-0.1094) -- (0,0.3345);
\draw[draw=figBlue,line width=1.1bp,line cap=round] (0,0.3345) -- (0.3378,0.0339);
\node[anchor=center,inner sep=0pt,scale=0.941,text=black] at (0.266,-0.2367) {\footnotesize $\frac{1}{2}$};
\node[anchor=south,inner sep=0pt,scale=0.941,text=black] at (0,-0.66) {\footnotesize $\mathcal{A}=3/2$};
\fill[figInk] (0.3378,0.0339) circle[radius=2.2bp];
\fill[figInk] (0,-0.3345) circle[radius=2.2bp];
\fill[figInk] (-0.1045,0.1094) circle[radius=2.2bp];
\fill[figInk] (-0.3378,-0.0339) circle[radius=2.2bp];
\fill[figInk] (0.1045,-0.1094) circle[radius=2.2bp];
\fill[figInk] (0,0.3345) circle[radius=2.2bp];
\end{scope}
\node[anchor=north west,inner sep=0pt,scale=0.941,text=black] at (2.9376bp,99.684bp) {\footnotesize (a)};
\node[anchor=north west,inner sep=0pt,scale=0.941,text=black] at (84.5376bp,99.684bp) {\footnotesize (b)};
\node[anchor=north west,inner sep=0pt,scale=0.941,text=black] at (166.1376bp,99.684bp) {\footnotesize (c)};
\end{tikzpicture}}
\caption{\label{fig:networks}Networks that attain the extremal action of a shared bit, with unit edges. (a) Three sites: the triangle of Bell pairs with weight $1/2$ has action $3/2$, and the balls of radius $1/2$ certify that no network does better. Dashed, the Steiner tree through the Fermat point, of length $\sqrt3$. (b) Regular tetrahedron: six Bell pairs with weight $1/3$, action $2$, certified by balls of radius $1/2$. (c) Its six edge midpoints: a closed hexagon with weights $1/2$, action $3/2$, certified by balls of radius $1/4$.}
\end{figure}
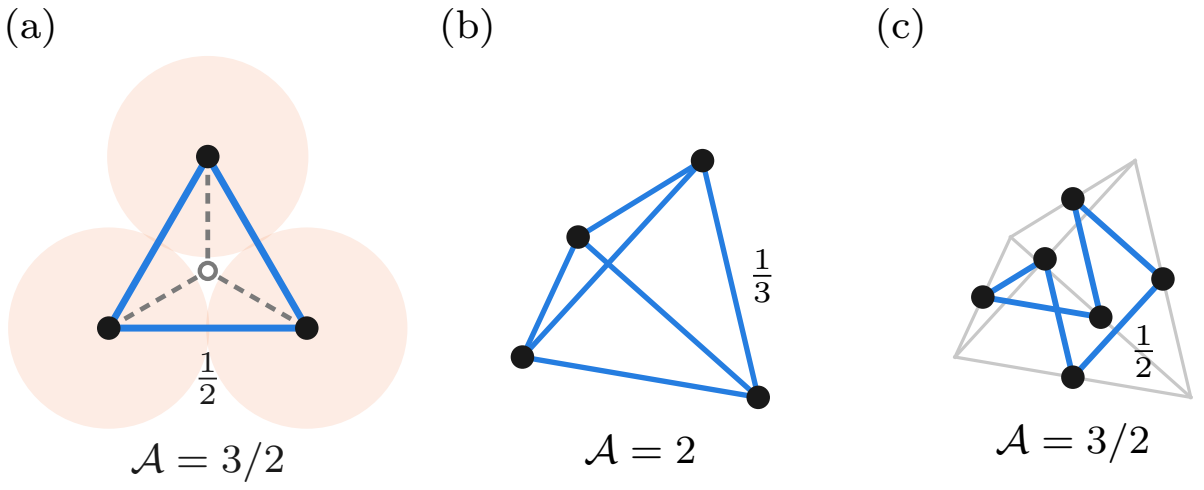

Part (b) is obtained from the duality theorem of linear programming, applied to the program of (a) without relays. Balls give the weights $r_s$ to the sets $\{s\}$, and the hyperplanes of Crofton's formula give each set $U$ that contains a fixed site the measure of the hyperplanes that split $S$ into $U$ and $S\setminus U$, which is a packing of value $W(S)$~\cite{Santalo1976,Schneider2014} (Sec.~\ref{sm:proof}). In (c) the lower bounds are given by balls or by Crofton's formula, and the upper bounds by the networks without relays of Fig.~\ref{fig:networks} and Table~\ref{tab:cert}.

The extremal action is compared in Table~\ref{tab:least} with $W(S)$ and with the Euclidean Steiner tree (certificates in Sec.~\ref{sm:values}). The cut relaxation and its integrality gap $2(1-1/k)$ are known in combinatorial optimization, where packings of cuts are the dual solutions that the primal--dual method grows as moats~\cite{GW1995}, and for two sites statement (a), with relays, is the asymptotic form of the quantum max-flow/min-cut theorem~\cite{Cui2016,VranaChristandl2017,Zhou2026}. Minimal cuts also give entanglement entropies in holographic tensor networks and in the bit threads of the Ryu--Takayanagi formula~\cite{Hayden2016,FreedmanHeadrick2017}, and minimal multiway cuts give multipartite measures~\cite{Gadde2022,PWW2023}. Here the cuts govern the asymptotic conversion into GHZ states. In tensor geometry the triangle network with action $3/2$ per bit is in Ref.~\cite{OpenAI2026a}, and Feng has derived its cut bounds~\cite{Feng2026}. Averages over hyperplane cuts~\cite{OpenAI2026a} bound $W(S)$ by the action of networks with relays~\cite{Feng2026,Zhang2026}, and Silva has shown by a cut argument that teleporting the bit from the center of a star of links is optimal~\cite{Silva2026}. The places are given in the Supplemental Material. We have not found this reading of the whole relaxation beyond two sites, with relays and with its dual packing, in the literature.

\textit{Which operations.}---The extremal action depends on the operations that are allowed. On three sites at unit distance the triangle of Bell pairs with weight $1/2$ has action $3/2$ (Fig.~\ref{fig:networks}a), and it produces $\GHZ$ because the asymptotic subrank of the matrix multiplication tensor is maximal~\cite{Strassen1987,VranaChristandl2017}, although the probability of success for $n$ shared bits is only $2^{-n/2+o(n)}$~\cite[Sec.~3.7]{Feng2026}, and no protocol does better (Sec.~\ref{sm:proof}). Under deterministic LOCC with vanishing error the same network gives GHZ states only at rate $3/4$. For networks of Bell pairs without relays the LOCC rate is fixed by partitions of the sites rather than by cuts~\cite{Sun2026,Shekhar2026}, and the extremal LOCC action is then the minimum spanning tree~\cite{Su2026} \U\ (Sec.~\ref{sm:proof}). This tree is longer than $\Ac_S$ by a factor of at most $2(1-1/k)$~\cite{GoemansBertsimas1993}, which is attained on regular simplices. Relays help LOCC. The bit can be routed along Steiner trees or packings of them~\cite{Meignant2019,Bauml2020}, or along trees found without solving the Steiner problem~\cite{Chelluri2026}, at a cost of $\sqrt3$ here instead of $2$, whereas under SLOCC relays never help. Prices are monotone under restriction, so we compare them with the extremal action of Eq.~\eqref{eq:leastaction}.

\begin{table}[b]
\caption{\label{tab:least}Extremal action $\Ac_S$ of a shared bit \U\ against its Euclidean price $W(S)$ \C\ and the Euclidean Steiner tree. Unit edges; $P$ is the perimeter.}
\begin{ruledtabular}
\begin{tabular}{lcccc}
Sites & $W$ & $\Ac_S$ & Steiner & $\Ac_S/W$\\
\hline
collinear triple, length 1 & 1 & 1 & 1 & 1\\
equilateral triangle & 1.5 & 1.5 & 1.7321 & 1\\
convex polygon & $P/2$ & $P/2$ & & 1\\
triangle and center & 1.5 & 1.5774 & 1.7321 & 1.052\\
regular tetrahedron & 1.8245 & 2 & 2.4392 & 1.096\\
tetrahedron and center & 1.8245 & 2.1124 & & 1.158\\
its edge midpoints & 1.1755 & 1.5 & & 1.276\\
regular 4-simplex & 2.0613 & 2.5 & & 1.213\\
simplex, $k=10$ & 2.7274 & 5 & & 1.833\\
simplex, $k=1000$ & 5.7453 & 500 & & 87.0\\
\end{tabular}
\end{ruledtabular}
\end{table}

\textit{Action gap.}---For a spectral point $\phi$ we define the action gap $\Gamma_\phi(S)=\Ac_S-\delta_\phi(S)$, with $\Ac_S$ computed in the metric $d_\phi$. It is nonnegative by Eq.~\eqref{eq:calibration} \U. On three sites the bound $\delta_\phi\le P_\phi/2$ is given for every spectral point by the triangle network of Fig.~\ref{fig:networks}(a)~\cite[Sec.~5.1]{OpenAI2026a}, and the theorem of Bryant and Tupper~\cite[Thm.~5]{BryantTupper2026} then becomes a statement on actions: $\omega=\sup_\phi P_\phi/\delta_\phi$ over three-site spectral diversities~\cite{Zhou2026,Feng2026}.

\begin{corollary}[\U]\label{cor:omega}
On three sites every spectral point prices the shared bit at its extremal action if and only if $\omega=2$.
\end{corollary}

From the bound $\omega\le9/4$, proved in 2026~\cite{OpenAI2026d,Pass2026,Amanov2026,Dogan2026}, we obtain $\delta_\phi\ge\frac89\Ac_S$ for every spectral point on three sites \U, as in Eq.~(11.6) of Ref.~\cite{OpenAI2026c} and Sec.~6.3 of Ref.~\cite{Feng2026}. If $\omega=9/4$, as claimed in Ref.~\cite{OpenAI2026c}, the bound is attained by a tree geometry~\cite[Sec.~1.3]{OpenAI2026c} in which three unit segments meet at a point and their free ends share a bit of price $8/3$ against an extremal action $3$ \C, so that a relative gap $\Gamma_\phi/\Ac_S=1/9$ exists already on three sites, and by Theorem~4.19 of Ref.~\cite{Zhou2026} every ratio $\delta_\phi/\Ac_S$ between $8/9$ and $1$ then occurs (Sec.~\ref{sm:three}). Without that claim we know of no gap on three sites.

On more sites the known window is wider. For every spectral point and every set $S$ of $r$ sites, Eq.~(27) of Ref.~\cite{Zhou2026} reads:
\begin{equation}
\frac4{r^2}\sum_{i<j}d_{ij}\le\delta_\phi(S)\le\frac1{r-1}\sum_{i<j}d_{ij}.
\label{eq:zhou}
\end{equation}
The upper bound is the action of the complete graph with weights $1/(r-1)$ \U, while the lower bound rests on the asymptotic rank of the tensors of complete graphs~\cite{Zhou2026b} \U\ and gives $\delta_\phi\ge[4(r-1)/r^2]\,\Ac_S$ on a regular simplex, that is $\frac89\Ac_S$ on three sites and $\frac34\Ac_S$ on four.

On the regular tetrahedron (Fig.~\ref{fig:networks}b) the Euclidean price $W=1.8245$ lies inside this window, $8.8\%$ below $\Ac_S=2$ \C. The mean width $W(S)$ is the value of the packing of cuts by the hyperplanes of Crofton's formula, and on every tetrahedron this packing is not optimal \U\ (Sec.~\ref{sm:proof}). Silva has compared $1.8245$ with the value $2$ of star networks and star metrics, and has found $W(S)$ without (H), as the limiting storage cost of the bit for a quantum memory~\cite{Silva2026}. Both bounds of Eq.~\eqref{eq:zhou} are satisfied by the Euclidean price in every configuration (Proposition~\ref{prop:least}(b) and Crofton's formula, Sec.~\ref{sm:four}). No gap is found for points in convex position in a plane (Table~\ref{tab:least}). On the six edge midpoints (Fig.~\ref{fig:networks}c) the values are $1.1755$ and $3/2$, and on regular simplices $W$ grows like $\sqrt{2\pi\ln k}$ while $\Ac_S$ grows like $k/2$. By the quantum functionals of Christandl, Vrana and Zuiddam~\cite{CVZ2023} a Bell pair between $x$ and $y$ is priced at $\theta_x+\theta_y$ (a star metric) and the shared bit at the length of the star, which is its extremal action (Sec.~\ref{sm:four}).

We obtain a test of (H). With the shared bit of four sites at price one, a regular tetrahedron has equal Bell-pair prices $d$ with $1/2\le d\le2/3$ by Eq.~\eqref{eq:zhou}, and the value $d=1/2$ (no gap) is given by the quantum functionals, while (H) gives $d=0.548$. An upper bound $d<0.548$ for all spectral points with equal Bell-pair prices on four sites would contradict (H). Any upper bound below $2/3$ must use that $\phi$ is additive under direct sums, the only axiom that is not satisfied by the geometric mean of the three balanced flattening ranks, which gives $d=2/3$ \U\ (Sec.~\ref{sm:four}). Grenfell claims that every $d$ of the window occurs~\cite{Grenfell2026} \C.

\textit{Alternating prices and gravity.}---Let $K$ be a closed triangulated $n$-manifold with edge lengths $\ell$, flat on each simplex, and let the vertices of each simplex $s$ share a bit whose Euclidean price is the first intrinsic volume $W(s)=V_1(s)$ \C, taken at a Euclidean point of its own for each simplex. We define the alternating price functional as:
\begin{equation}
\Wc_K(\ell)=\sum_{s\in K,\ \dim s\ge1}(-1)^{n-\dim s}\,W(s)=\sum_{e}\ell_e\,\kappa_e,
\label{eq:alternating}
\end{equation}
with $\kappa_e=\sum_{s\supseteq e}(-1)^{n-\dim s}\gamma(e,s)$ and $\gamma(e,s)$ the external angle of $s$ at the edge $e$.

\begin{proposition}[\U]\label{prop:alt}
(a) $\Wc_K=(-1)^{n-1}V_1(K)$, where $V_1(K)=\sum_s V_1(\relint s)$ extends $V_1$ to $K$ by additivity.
(b) For $n=3$, $\kappa_e=\varepsilon_e/2\pi$, with $\varepsilon_e$ the deficit angle, so that $2\pi\Wc_K=\sum_e\ell_e\varepsilon_e$ is the Regge action~\cite{Regge1961,Silva2026}.
(c) For every even $n$, $\kappa_e=0$ at every edge, so that $\Wc_K\equiv0$.
(d) For the boundary of a convex $(n+1)$-polytope $P$, $\Wc_{\partial P}=\bigl(1-(-1)^n\bigr)V_1(P)$.
(e) For odd $n$ and smooth fat triangulations of a closed Riemannian $n$-manifold $M$, with geodesic edge lengths and mesh tending to zero, $\Wc_K$ tends to $c_n\int_M\mathcal{L}_{(n-1)/2}$, with $\mathcal{L}_p$ the Lovelock density of order $p$~\cite{Lovelock1971}: the scalar curvature with $c_3=1/4\pi$ for $n=3$, and the Gauss--Bonnet density with $c_5=1/32\pi^2$ for $n=5$.
\end{proposition}

These facts are known in the language of curvature. For odd $n$ the functional $V_1(K)$ is the Lipschitz--Killing curvature that Cheeger, M\"uller and Schrader place on the edges of a piecewise flat space~\cite{CMS1984}, written in Ref.~\cite{Nelson2026} with a factor $(2\pi)^{(n-1)/2}$, and $\kappa_e$ is, up to sign, Banchoff's curvature~\cite[Thm.~3]{Banchoff1967} of the section of $K$ normal to $e$. Part (a) is obtained from an Euler-type relation for intrinsic volumes~\cite{Sallee1968,McMullen1977}, and (d) from (a) and additivity. Part (b) is the identity of Refs.~\cite{Silva2026,SilvaQRT}, and by Schl\"afli's identity the stationary points of $\Wc_K$ for $n=3$ are the flat solutions of Regge calculus. Cheeger, M\"uller and Schrader obtain (c) without an embedding, by writing the curvatures through interior angles of even dimension, and (d) for odd $n$ follows from their boundary term~\cite[pp.~422--423]{CMS1984}. Part (e) is their convergence theorem combined with Weyl's tube formula~\cite{Weyl1939}. Only the term of order $(n-1)/2$ appears, so that the Einstein--Hilbert action is obtained only for $n=3$ (Table~\ref{tab:dims}). The other credits are given in Sec.~\ref{sm:alt}, with a short proof of (c) by an identity for Gaussian orthant probabilities.

The identity with the Regge action rests on the Euclidean point: with the star prices of the quantum functionals the alternating sum is $2\sum_v\theta_v$ for odd $n$ and zero for even $n$ (Sec.~\ref{sm:alt}), and on a flat unit torus with grid spacing $1/m$ Silva has found two spectral points with the same prices on all edges and faces and with alternating sums $0$ (Euclidean point, \C) and $m^2$ (star prices, by the same count)~\cite[Thm.~1]{Silva2026}. We take one Euclidean point per simplex, since a single point would need a Euclidean embedding of the vertices with the given lengths, which a curved $K$ lacks in general.

Prices also fix the degree of what they can sum~\cite{SilvaQRT}. Every Euclidean price scales with dilations~\cite[Thm.~1.1]{OpenAI2026a}, while the Regge action $\sum_tA_t\varepsilon_t$ of a four-manifold (a sum over its triangles $t$) is of degree two in the lengths. Hence no linear combination of mean widths of simplices with constant coefficients equals it \U, and under (H) no such combination of Euclidean prices of shared bits does \C. In every dimension the Regge action is $2\pi V_{n-2}(K)$, an intrinsic volume of degree $n-2$~\cite{SilvaQRT} (Sec.~\ref{sm:alt}).

\textit{Conclusions.}---A price is not an action but a calibration of actions. The price of a shared bit is bounded by every network that produces it, and the best such bound is given by a Steiner cut program that asymptotic restriction saturates, that relays do not lower and that becomes the minimum spanning tree under LOCC without relays~\cite{Su2026}. This extremal action is least over networks and largest over packings of cuts, and it is attained by every spectral point on three sites exactly when $\omega=2$. A gap is produced there by the claimed value $\omega=9/4$, and from four sites on by the Euclidean geometry if (H) holds. Summed with alternating signs over a triangulation, Euclidean prices give zero in even dimensions and the Lipschitz--Killing curvature of the edges in odd ones, whose continuum limit is the Lovelock action of order $(n-1)/2$. For $n=3$ this sum gives the Regge action~\cite{Silva2026}, whose stationary points are the flat metrics.

We leave two problems open. The first is a proof of the four-site gap that does not rest on the preprints. A spectral point with equal Bell-pair prices $d>1/2$ on four sites (with the shared bit at price one), found without them, would give it. The second is the least action under LOCC with relays, which lies between $\Ac_S$ and the Steiner tree.

\begin{acknowledgments}
The author acknowledges funding from research projects 2025-2732-18, Ministerio de Ciencia y Universidades, Gobierno de Espa\~na, and P-8912-2025, Fundaci\'on S\'eneca (CARM, Murcia, Espa\~na).

\emph{Data availability.} The results of this work are analytical, and no experimental or observational data were used. The computations listed in Sec.~\ref{sm:scripts} of the SM are independent checks of the proofs and of the tables. Their scripts and the logs that they generate are available from the author upon reasonable request.

\emph{Use of AI tools.} Literature search, derivations, numerical checks (listed in Sec.~\ref{sm:scripts} of the SM) and drafting of this manuscript were assisted by the AI system Claude (Anthropic; models Claude Opus 5.5, Claude Opus 5.6 and Claude Fable 5.2). The preprints~\cite{OpenAI2026a,OpenAI2026c,OpenAI2026d,Grenfell2026} are AI-generated works. They enter through hypothesis (H), the claim $\omega=9/4$ and the claims of Ref.~\cite{Grenfell2026}, which are used only in statements labeled \C, through statements that are quoted and not used, and through the bound $\omega\le9/4$, which is used with the proofs of Refs.~\cite{Pass2026,Amanov2026,Dogan2026}. The author directed the work, checked all statements, derivations and references, and takes full responsibility for the content.
\end{acknowledgments}

\clearpage
\onecolumngrid
\begin{center}
{\large\bfseries Supplemental Material\\[4pt]
Extremal action and the price of shared entanglement in tensor geometry}\\[8pt]
E.~Torrente-Luj\'an\\[2pt]
{\small\itshape Departamento de F\'isica, Universidad de Murcia, Campus de Espinardo, E-30100 Murcia, Spain}
\end{center}
\twocolumngrid
\setcounter{equation}{0}
\setcounter{theorem}{0}
\setcounter{table}{0}
\setcounter{figure}{0}
\setcounter{section}{0}
\setcounter{secnumdepth}{2}
\renewcommand{\theequation}{S\arabic{equation}}
\renewcommand{\thetheorem}{S\arabic{theorem}}
\renewcommand{\thetable}{S\arabic{table}}
\renewcommand{\thefigure}{S\arabic{figure}}
\renewcommand{\thesection}{S\arabic{section}}
\renewcommand{\theHequation}{S\arabic{equation}}
\renewcommand{\theHtheorem}{S\arabic{theorem}}
\renewcommand{\theHtable}{S\arabic{table}}
\renewcommand{\theHfigure}{S\arabic{figure}}
\renewcommand{\theHsection}{S\arabic{section}}

This Supplemental Material contains the conventions and the dictionary of the Letter (Sec.~\ref{sm:conv}), the proof of Proposition~1 with the extremal action under LOCC (Sec.~\ref{sm:proof}), the exact values of Table~I (Sec.~\ref{sm:values}), the three-site statements (Sec.~\ref{sm:three}), the bounds for more sites (Sec.~\ref{sm:four}), the alternating price functional (Sec.~\ref{sm:alt}) and the check scripts with the Lean statements (Sec.~\ref{sm:scripts}). The labels of the Letter are kept. A statement labeled \C\ rests on hypothesis (H), on the value $\omega=9/4$ claimed in Ref.~\cite{OpenAI2026c}, or on another claim of the tensor-geometry preprints, cited beside the statement. The main ones are Theorem~3.1 of Ref.~\cite{OpenAI2026a}, Theorems~1.4 and~4.19 of Ref.~\cite{Zhou2026} and the claims of Ref.~\cite{Grenfell2026}. A statement labeled \U\ uses none of these claims. Its proof, given in the Letter or here, may use other cited theorems, some of them in recent preprints. Such are Theorem~5 of Ref.~\cite{BryantTupper2026}, the partition formula for the LOCC rate~\cite{Sun2026,Shekhar2026,Ishihara2026}, the bound $\omega\le9/4$, which has independent proofs~\cite{Pass2026,Amanov2026,Dogan2026}, and the bound on the asymptotic rank of complete graphs, which has two~\cite{Zhou2026b,Khoruzhii2026}.

\section{Conventions and dictionary}\label{sm:conv}

\emph{Tensors.} A $k$-party tensor is an element $T\in V_1\otimes\cdots\otimes V_k$ of complex vector spaces, and we say that $T$ restricts to $T'$ (written $T\ge T'$) if $T'=(A_1\otimes\cdots\otimes A_k)T$ for linear maps $A_i$, which is the exact conversion by stochastic local operations and classical communication (SLOCC) of quantum information~\cite{VranaChristandl2017,Christandl2024}. Asymptotic restriction $T\gtrsim T'$ is defined by $T^{\otimes n}\otimes\langle2^{o(n)}\rangle\ge T'^{\otimes n}$. A spectral point is a map $\phi$ from $k$-party tensors to $\mathbb{R}_{\ge0}$ that is monotone under restriction, additive under direct sums, multiplicative under tensor products and normalized ($\phi(\langle r\rangle)=r$ on the unit tensor $\langle r\rangle=\sum_{i<r}e_i\otimes\cdots\otimes e_i$). By Strassen's theorem~\cite{Strassen1988} the relation $T\gtrsim T'$ holds if and only if $\phi(T)\ge\phi(T')$ for every spectral point, and Eq.~\eqref{eq:strassen} of the Letter (Strassen's duality) follows. If $\tilde Q(T)>1$, the unit tensor $\langle2^{o(n)}\rangle$ is obtained from $o(n)$ more copies of $T$, and $T\gtrsim T'$ then means $T^{\otimes(n+o(n))}\ge T'^{\otimes n}$. This is the case for $\langle S\rangle$ and, by Theorem~1 of Ref.~\cite{VranaChristandl2017}, for every network on $S$ whose cuts all have positive weight.

\emph{Sites and prices.} The $k$ parties are called sites. For two sites $x$ and $y$ the Bell pair $\mathrm{EPR}_{xy}=\sum_{i=0,1}|ii\rangle$ is placed on $x$ and $y$ (with the trivial vector at the other sites), and its price is $d_\phi(x,y)=\log_2\phi(\mathrm{EPR}_{xy})$. The triangle inequality is proved by entanglement swapping: the functional $\sum_i\langle ii|$ applied at $y$ to $\mathrm{EPR}_{xy}\otimes\mathrm{EPR}_{yz}$ gives $\mathrm{EPR}_{xz}$ (Eq.~\eqref{eq:swap} below), so that $d_\phi$ is a pseudometric on the sites (two distinct sites can be at distance zero). For a set $S$ of sites the price of the bit shared by all sites of $S$ is $\delta_\phi(S)=\log_2\phi(\langle S\rangle)$. The normalization gives $\delta_\phi=1$ on the set of all $k$ sites. In the Euclidean geometry the prices are proportional to mean widths~\cite[Thm.~1.1]{OpenAI2026a}. The Letter scales them so that a segment has its length as width (Zhou writes the scale as $\sqrt{2\pi}\,\mathbb{E}\max_{x\in S}\langle g,x\rangle$~\cite{Zhou2026}).

\emph{Networks.} A network $N$ on $S$ is a finite graph $G$ with vertex set $S\cup R$, where $R$ is the set of relays, and with real weights $w_e\ge0$. For every integer $n\ge1$ we write $\Phi_n(N)$ for the tensor with one party at each vertex (sites and relays) and a Bell pair of dimension $2^{\lfloor nw_e\rfloor}$ on each edge $e$. The relation $\Phi_n(N)\trianglerighteq T$ means that $T$ is obtained from $\Phi_n(N)$ by linear maps at the sites and linear functionals at the relays, and the rate of $N$ is defined as:
\begin{equation}
\rho(N)=\lim_{n\to\infty}\frac1n\max\{m:\ \Phi_n(N)\trianglerighteq\langle S\rangle^{\otimes m}\},
\label{eq:rate}
\end{equation}
and we say that $N$ produces $\langle S\rangle$ if $\rho(N)\ge1$. A Bell pair is discarded by a functional at each end, and a Bell pair of dimension $2^a$ restricts to one of dimension $2^b$ for $b\le a$. Hence the maximum in Eq.~\eqref{eq:rate} is superadditive in $n$, since $\lfloor(n+n')w_e\rfloor\ge\lfloor nw_e\rfloor+\lfloor n'w_e\rfloor$, the limit exists by Fekete's lemma, and $\rho$ does not decrease when weights grow.

\emph{Calibration.} Without relays, multiplicativity gives:
\begin{equation*}
\log_2\phi(\Phi_n(N))=\log_2\phi\Bigl(\bigotimes_e\mathrm{EPR}_e^{\otimes\lfloor nw_e\rfloor}\Bigr)\le n\,\Ac_{d_\phi}(N).
\end{equation*}
If $\Phi_n(N)\ge\langle S\rangle^{\otimes m}$, the bound $m\,\delta_\phi(S)\le n\,\Ac_{d_\phi}(N)$ is given by monotonicity, so that Eq.~\eqref{eq:calibration} of the Letter \U\ is obtained in the limit $m/n\to\rho(N)\ge1$. For trees, also through auxiliary vertices, the bound is stated for every spectral point in Eq.~(2.1) of Ref.~\cite{OpenAI2026a}. For the Euclidean point and networks on the sites it is the case of Bell pairs of Lemma~1 of Ref.~\cite{Rao2026}, which also allows states shared by more than two sites. It is stated in Sec.~3.1 of Ref.~\cite{Feng2026} and used for sites in the plane (Sec.~3.7). A spectral point of $k$-party tensors does not see relays. We place them in a metric space $(X,d)$ whose distances between sites are those of $d_\phi$ (a pseudometric is allowed). A network that produces $\langle S\rangle$ meets the cut condition, and we split off its relays without raising the action (Sec.~\ref{sm:proof}) so that the network on $S$ that is left produces $\langle S\rangle$ and calibrates with an action that is not larger. Eq.~\eqref{eq:calibration} thus holds with relays \U, and no positions of the relays in the geometry of $\phi$ (as in Eq.~(2.1) of Ref.~\cite{OpenAI2026a} or Theorem~3.19 of Ref.~\cite{Zhou2026}) are needed.

\emph{Dictionary.} The correspondences between action principles and tensor prices are listed in Table~\ref{tab:dict}. Most lines are readings of known results, and the table is a dictionary of structures, not evidence for a new variational law. The word extremal is used in two senses. The action of a shared bit is least over networks and largest over packings of cuts (Proposition~1(b)), as the distance between two points is the least length of a path and the largest difference of a 1-Lipschitz potential. In the calculus of variations an extremal is a stationary point, which need not be an extremum, and in this sense the flat solutions of Regge calculus are the extremals of the alternating functional of Proposition~3 for $n=3$.

\begin{table*}[t]
\caption{\label{tab:dict}Action principles and tensor prices.}
\begin{ruledtabular}
\begin{tabular}{lll}
Physics & Tensor geometry & Status\\
\hline
action, optical length & action $\sum w\,d$ of a network, Eq.~\eqref{eq:action} & definition\\
Fermat's principle & a Bell pair costs its length~\cite{OpenAI2026a} & \C\\
Bellman's optimality & a relay on a geodesic is free~\cite[Thm.~3.1(1)]{OpenAI2026a} & \C\\
calibration, Hamilton--Jacobi & $\delta_\phi\le\Ac_{d_\phi}(N)$, Eq.~\eqref{eq:calibration}, with or without relays & \U\\
geodesic distance, min $=$ max & $\Ac_S$, least over networks and largest over packings of cuts, Prop.~1(b) & \U\\
equilibrium of Varignon & largest price, a Fermat--Weber median~\cite[Thm.~3.1(2)]{OpenAI2026a} and~\cite[Thm.~1.4]{Zhou2026} & \C\\
Maupertuis, Jacobi metric & a spectral point fixes the metric $d_\phi$ in which actions are measured & analogy\\
min--max duality, least diversity & Strassen's duality, Eq.~\eqref{eq:strassen}, with $\tilde Q$ as a minimum over spectral points & \U\\
sum over paths & $\phi(T\oplus T')=\phi(T)+\phi(T')$, characters & analogy\\
classical limit $\hbar\to0$ & $\frac1n\log$ of $n$ copies $\to\max$, Maslov dequantization~\cite{Litvinov2007} & analogy\\
Regge action in 3D & alternating sum of mean widths, Prop.~3(b)~\cite{Silva2026} & \U\\
\end{tabular}
\end{ruledtabular}
\end{table*}

\section{Proof of Proposition 1 and the extremal action under LOCC}\label{sm:proof}

\emph{Cuts.} For a set $U$ of vertices we write $w(\partial U)$ for the total weight of the edges with one end in $U$, and we say that $U$ separates two sites if $U\cap S$ and $S\setminus U$ are both nonempty. By Menger's theorem the smallest weight of such a cut is given by $\lambda_S=\min_{x\ne y\in S}\lambda(x,y)$, where $\lambda(x,y)$ is the weighted local edge connectivity (the largest flow from $x$ to $y$).

\emph{Necessity in (a).} The parties are grouped into $U$ and its complement. The flattening of $\Phi_n(N)$ across this grouping has rank at most $2^{n\,w(\partial U)}$, and this rank is not increased by the linear maps at the sites and the functionals at the relays (each acts on one side at a time). The flattening of $\langle S\rangle^{\otimes m}$ across $(U\cap S,\,S\setminus U)$ has rank $2^m$, hence $m\le n\,w(\partial U)$ whenever $\Phi_n(N)\trianglerighteq\langle S\rangle^{\otimes m}$, and $\rho(N)\le\lambda_S$ follows.

\emph{Sufficiency in (a).} Let $\lambda_S\ge1$. We first take rational weights, and an integer $q$ with $qw_e\in\mathbb{Z}$ for all edges. Each edge $e$ of $N$ is replaced by $2qw_e$ parallel edges. In the multigraph $G_2$ obtained in this way every vertex has even degree and every edge has a parallel twin, so that no edge is a cut edge, and the local edge connectivity of $G_2$ between two sites is $2q$ times that of $N$ (hence at least $2q$).

\begin{lemma}[Mader~\cite{Mader1978}; see Ref.~\cite{ChekuriKorula2009}, Thm.~1.2]\label{lem:mader}
Let $s$ be a vertex of an undirected multigraph with degree different from $3$, not incident to a cut edge. Then there are two edges $su$ and $sv$ whose replacement by one edge $uv$ preserves $\lambda(x,y)$ for all vertices $x,y\ne s$.
\end{lemma}

Every degree is kept even by splitting, and a multigraph whose degrees are all even has no cut edge. Lemma~\ref{lem:mader} is therefore applied again and again at a relay until the relay has no edges left (a loop $uu$, which appears when $u=v$, is deleted). A multigraph $H$ on $S$ is obtained by doing this at every relay, with the same local edge connectivity between sites and hence with edge connectivity $\lambda(H)\ge2q$.

Now we take $n=2qm$ copies, in which each edge $e$ of $N$ carries a Bell pair of dimension $2^{nw_e}=(2^m)^{2qw_e}$, that is, one Bell pair of dimension $2^m$ on each of the $2qw_e$ parallel edges of $G_2$. A splitting of $su$ and $sv$ at the relay applies the functional $\sum_i\langle ii|$ to the two ends $s$ and $s'$ held there (one from each pair) and leaves a Bell pair of dimension $2^m$ on $uv$:
\begin{equation}
\Bigl(\sum_i\langle i|_s\langle i|_{s'}\Bigr)\sum_{j,l}|j\rangle_u|j\rangle_s\,|l\rangle_{s'}|l\rangle_v=\sum_j|j\rangle_u|j\rangle_v .
\label{eq:swap}
\end{equation}
This is entanglement swapping, written as a restriction of tensors. After all splittings $\Phi_n(N)\trianglerighteq\Psi^{\otimes m}$ is obtained, where $\Psi$ is the tensor of $H$ with a Bell pair of dimension $2$ on each edge. By the theorem of Vrana and Christandl (Theorem~1 of Ref.~\cite{VranaChristandl2017}) the restriction $\Psi^{\otimes(m+o(m))}\ge\langle S\rangle^{\otimes\lambda(H)m}$ holds with the sites as the parties of both tensors, and since $\lambda(H)\ge2q$, about $n$ copies of $N$ give $n$ copies of $\langle S\rangle$ (up to $o(n)$), so that $\rho(N)\ge1$. With necessity and a rescaling of the weights (all divided by $\lambda_S$), $\rho(N)=\lambda_S$ is proved for rational weights. For real weights, a network $N'$ with rational weights $(1-\varepsilon)w_e\le w'_e\le w_e$ gives $\rho(N)\ge\rho(N')=\lambda_S(N')\ge(1-\varepsilon)\lambda_S$ for every $\varepsilon>0$, since $\rho$ does not decrease when weights grow, and $\rho(N)=\lambda_S$ follows for every network.

\emph{Relays never lower the action.} Each splitting replaces the edges $su$ and $sv$ by an edge $uv$ with $d(u,v)\le d(u,s)+d(s,v)$, so that the splittings, applied to a network with rational weights that meets the cut condition, give a network on $S$ that meets it with an action that is not larger (once the weights are divided by $2q$). For real weights we first raise each weight to a rational $w'_e$ with $w_e\le w'_e\le(1+\varepsilon)w_e$, which keeps the cut condition and gives a network on $S$ with an action of at most $(1+\varepsilon)\Ac_d(N)$. The least action of the networks on $S$ that meet the cut condition is the minimum of a linear program. It is at most $(1+\varepsilon)\Ac_d(N)$ for every $\varepsilon>0$ and hence at most $\Ac_d(N)$, so that the infimum of Eq.~\eqref{eq:leastaction} of the Letter is attained without relays. It depends only on the distances between the sites. This is the parsimonious property of the cut relaxation, which was proved for survivable networks by Goemans and Bertsimas~\cite{GoemansBertsimas1993}, and it is confirmed by the script \texttt{c2\_v2\_checks.py} with linear programs that place up to twenty relays at random points of the plane and of space.

The extremal action is then the minimum of $\sum_ew_e\,d(e)$ over weights on the pairs of sites, subject to $w(\partial U)\ge1$ for every set $U$ that separates two sites (the cut condition). This is the undirected cut relaxation of the Steiner tree problem~\cite{AKR1995,GW1995}, and the same splitting of the relays is used in the packing of Steiner trees~\cite{Kriesell2003,Lau2007}. For LOCC through relays two bounds are known (Theorem~4 of Ref.~\cite{Bauml2020}): the minimum Steiner cut bounds the rate of GHZ states from above, and packings of Steiner trees reach half of it. Statement (a) shows that asymptotic restriction attains the cut itself. For two sites the cut condition with relays follows from Menger's theorem~\cite[Sec.~3]{VranaChristandl2017}, and it is stated in tensor geometry as an asymptotic form of the quantum max-flow/min-cut theorem in Sec.~3.3 of Ref.~\cite{Zhou2026}. On a metric space the value of the relaxation is half the Held--Karp bound of the travelling salesman problem on $S$~\cite[Thm.~6]{GoemansBertsimas1993}. The extremal action is therefore at most half the length of the shortest closed tour through the sites, which is the bound that Grenfell obtains for every spectral point from the triangle bound and submodularity (Eq.~(2.4) of Ref.~\cite{Grenfell2026}). The two values agree in every row of Table~I of the Letter. They can differ from six sites on (\texttt{c5\_v6\_checks.py}).

\emph{LOCC without relays.} For a network on $S$ without relays, the vanishing-error LOCC rate of GHZ states is $\tau(w)=\min_P w(\partial P)/(|P|-1)$ over the partitions $P$ of $S$ into at least two blocks, where $w(\partial P)$ is the weight of the edges between different blocks (Theorem~1 of Ref.~\cite{Sun2026}, Theorem~6.3 of Ref.~\cite{Shekhar2026} and Theorem~2 of Ref.~\cite{Ishihara2026}). Let $\tau(w)\ge1$. For $t\ge0$ we let $P_t$ be the partition of $S$ into the connected components of the graph of the pairs at distance at most $t$, and since every edge between two blocks of $P_t$ is longer than $t$, we obtain:
\begin{equation}
\sum_ew_e\,d(e)=\int_0^\infty w(\{e:d(e)>t\})\,dt\ge\int_0^\infty\bigl(|P_t|-1\bigr)\,dt.
\label{eq:mst}
\end{equation}
The right side is the length of the minimum spanning tree (MST) of $S$, as Kruskal's algorithm shows~\cite{Kruskal1956}, and the partitions $P_t$, each with the weight $dt$, are the dual certificate, since a pair $e$ joins two blocks of $P_t$ only for $t<d(e)$. The MST with unit weights reaches $\tau=1$ (tree fusion, Lemma~4.3 of Ref.~\cite{Shekhar2026}), so that the extremal LOCC action without relays is the MST \U. The result is due to Su (Sec.~4 of Ref.~\cite{Su2026}). There the same partition bound is integrated over the thresholds of Kruskal's algorithm, and the converse is proved for separable channels. A network $w$ that meets the cut condition has $w(\partial P)=\frac12\sum_{B\in P}w(\partial B)\ge|P|/2$, since every block of $P$ is a cut that separates two sites, and $2(1-1/k)\,w$ then has $\tau\ge1$ because $|P|\le k$, which gives $\mathrm{MST}\le2(1-1/k)\Ac_S$ with equality on the regular simplex (where the MST has length $k-1$). The triangle of Fig.~1(a) of the Letter has $\tau=\frac32/2=\frac34$. For one Bell pair on each edge the rate $3/2$ is Corollary~2 of Ref.~\cite{Pei2026}. With relays the least LOCC action lies between $\Ac_S$ and the Steiner tree, and bounds with helper sites (which play the role of relays) are given in Refs.~\cite{Ishihara2026,Qian2026}.

\emph{Probability of success.} We take an extremal network without relays in which the edges at every site have total weight one (it exists by the parsimonious property~\cite{GoemansBertsimas1993}), so that the total weight of the network is $k/2$. If all triangle inequalities between the sites are strict, every extremal network without relays is of this kind, since the action would be lowered by a splitting at a site of larger weight (\texttt{c5\_v6\_checks.py}). From $n+o(n)$ copies of the network, $n$ shared bits are obtained exactly by LOCC with a probability of at most $2^{-n(k-2)/2+o(n)}$ \U, and this exponent, which is the total weight minus the weight of the smallest cut, is attained by a protocol of Bug\'ar and Vrana (Example~4.8 of Ref.~\cite{Bugar2024}). For the bound we set $f_z=p_z$ (an exact output) in Eq.~(121) of Ref.~\cite{Shekhar2026} for the partition into single sites, and the sum over the branches $z$ gives a probability of at most $2^{nk/2+o(n)}/2^{n(k-1)}$. The same bound, for separable operations and at every finite $n$, is the case of the partition into single sites of Theorem~1(a) of Ref.~\cite{Qian2026}, and Theorem~1(b) there gives the best exponent of an exact output at every rate, for weighted hypergraphs whose sites all receive the state. At rate one we obtain from it the exponent $\max_P[\,|P|-1-w(\partial P)]$, which is $(k-2)/2$ since $w(\partial P)\ge|P|/2$, with equality for the partition into single sites. On three sites the bound is $2^{-n/2+o(n)}$. It is the bound of Pei for an exact output (Eq.~(5) of Ref.~\cite{Pei2026}), and the protocol in Sec.~3.7 of Ref.~\cite{Feng2026} attains it. For general states the best rate at each exponent of the probability is given by an infimum over the asymptotic spectrum of LOCC transformations~\cite{JensenVrana2018}. The extremal action thus counts Bell pairs per successful attempt, and not the mean consumption of a protocol.

\emph{Network coding.} Classical multicast with network coding on undirected graphs is also bounded by cuts~\cite{LiLi2004}, and the gap between coding and the packing of Steiner trees, which equals the integrality gap of the bidirected cut relaxation~\cite{AgarwalCharikar2004}, lies between $6/5$~\cite{Vicari2020} and $1.898$~\cite{PaschmannsTraub2026}, after the first bound below $2$ of Ref.~\cite{BGT2024}.

\emph{Duality in (b).} The dual program asks for the largest value of $\sum_Uy_U$ over weights $y_U\ge0$ on the sets $U\subset S$ that separate two sites, with $\sum_Uy_U\le d(s,t)$ over the sets $U$ that separate $s$ and $t$, for all $s\ne t$ (a packing of cuts). Both programs are feasible (with all weights one in the primal and $y=0$ in the dual), so that both optima are attained and equal, which is the first statement of (b) \U. The primal--dual method~\cite{GW1995} grows such a packing as a family of moats, which is not optimal in general. By complementary slackness every optimal network crosses each set of an optimal packing with weight exactly one.

\emph{The ball bound in (b).} The sets $\{s\}$ with weights $r_s$ form a packing, since only $\{s\}$ and $\{t\}$ among them separate $s$ and $t$. The bound also has a direct proof, with relays. Let $N$ satisfy the cut condition, and let $r_s+r_t\le d(s,t)$ for $s\ne t$. For $0<\tau<r_s$ the set $U_s(\tau)$ of vertices at distance less than $\tau$ from $s$ contains $s$ and no other site (since $r_s\le d(s,t)$), so that $w(\partial U_s(\tau))\ge1$, and an edge $pq$ crosses $\partial U_s(\tau)$ when $\tau$ lies between $d(s,p)$ and $d(s,q)$. We integrate over $\tau\in(0,r_s)$ and sum over $s$, which gives:
\begin{equation}
\sum_sr_s\le\sum_{pq}w_{pq}\sum_sc_s(pq),
\label{eq:balls}
\end{equation}
where $c_s(pq)$ is the length of the part of $(0,r_s)$ between $d(s,p)$ and $d(s,q)$. The open balls $B(s,r_s)$ are disjoint (a common point $x$ would give $d(s,t)<r_s+r_t$), and a site with neither $p$ nor $q$ in its ball has $c_s(pq)=0$. If only $s$ has $p$ or $q$ in its ball, $c_s(pq)$ is bounded by $|d(s,p)-d(s,q)|\le d(p,q)$ (the triangle inequality). If $p\in B(s,r_s)$ and $q\in B(t,r_t)$ with $s\ne t$, the triangle inequality $d(s,t)\le d(s,p)+d(p,q)+d(q,t)$ gives:
\begin{equation}
c_s+c_t\le r_s-d(s,p)+r_t-d(t,q)\le d(p,q).
\label{eq:twoballs}
\end{equation}
In all cases $\sum_sc_s(pq)\le d(p,q)$, and Eq.~\eqref{eq:balls} gives $\sum_sr_s\le\Ac_d(N)$. Thus the bound holds in every metric space, since only the triangle inequality has been used.

\begin{table}[t]
\caption{\label{tab:cert}Primal networks with weights $w$ and dual certificates for Table~I. $K_k$ is the complete graph on the $k$ vertices, $R_k=\sqrt{(k-1)/2k}$ the distance from the center of the regular simplex to a vertex, and $r_a=\frac12(d_{ab}+d_{ac}-d_{bc})$ for three sites $a,b,c$.}
\begin{ruledtabular}
\begin{tabular}{lll}
Sites & network & certificate\\
\hline
three points & triangle, $w=\frac12$ & balls of radius $r_a$\\
regular simplex & $K_k$, $w=\frac1{k-1}$ & balls of radius $\frac12$\\
simplex, center & $K_k$ and star, $w=\frac1k$ & radii $\frac12$, $R_k-\frac12$\\
planar convex & hull, $w=\frac12$ & Crofton, $W=P/2$\\
edge midpoints & hexagon, $w=\frac12$ & balls of radius $\frac14$\\
\end{tabular}
\end{ruledtabular}
\end{table}

\emph{The Crofton bound in (b).} In $\mathbb{R}^D$ let $\mu$ be the motion-invariant measure on hyperplanes, normalized so that the hyperplanes that meet a segment have the measure of its length. The hyperplanes that meet a convex body $K$ then have measure $W(K)$ (Crofton's formula), which is the mean width in this normalization~\cite{Santalo1976,Schneider2014}. A hyperplane that meets the convex hull of $S$ and avoids the vertices of $N$ splits the vertices into a cut that separates two sites, so that the edges it crosses carry weight at least one, and the bound $W(S)\le\sum_ew_e\,|e|=\Ac(N)$ is obtained by integration over $\mu$. Averages over hyperplane cuts are introduced in Sec.~1.1 of Ref.~\cite{OpenAI2026a}, where they give the length of a Bell pair and the mean width of a shared bit. The mean-width diversity is a nonnegative combination of cut diversities~\cite[Props.~7 and~9]{BryantTupper2014}. In Ref.~\cite{Zhou2026} (after Proposition~4.23) the Euclidean price of each subset is written as the probability that a random hyperplane cut splits it, which is the packing used below. Feng integrates over lines in the plane, with internal sites, to show that a network that meets every cut costs at least the price~\cite[Sec.~12.9]{Feng2026}, and in the plane the same measure on lines gives the packing of cuts defined below. Zhang bounds the average for the output of an exact network with inner vertices by its action~\cite[Prop.~2.3]{Zhang2026}, which gives $W(S)\le\Ac(N)$ when $N$ gives one copy of $\langle S\rangle$ exactly. In the dual program each set $U$ that contains a fixed site $s_0$ is given the measure of the hyperplanes that split $S$ into $U$ and $S\setminus U$, and the other sets are given no weight. This packing is tight on every pair, since the hyperplanes that separate $s$ and $t$ have the measure $d(s,t)$, and its value is $W(S)$. Under (H) $W(S)$ is the Euclidean price of $\GHZ$ \C. From complementary slackness we obtain a criterion: $W(S)=\Ac_S$ if and only if some network on $S$ that meets the cut condition is crossed with weight exactly one by almost every hyperplane that meets the convex hull of $S$ \U. The hull of points in convex position in a plane, with weights $\frac12$, is such a network. Four sites that are not in a plane have none: each of their seven splits $1|3$ and $2|2$ is induced by hyperplanes of positive measure, and if all seven cuts were crossed with weight one, the total weight $\sum_ew_e$ would be $2$ by the four cuts $1|3$ and $3/2$ by the three cuts $2|2$, since each pair is crossed by exactly two cuts of each kind. Hence $W<\Ac_S$ on every tetrahedron, before either value is computed \U\ (\texttt{c5\_v6\_checks.py}).

\section{Exact values}\label{sm:values}

For each line of Table~I of the Letter, a network that meets the cut condition (the primal) and a dual certificate with the same value (balls or Crofton) are given in Table~\ref{tab:cert}. Both are checked by the script \texttt{c1\_table\_values.py} (Sec.~\ref{sm:scripts}).

\emph{Cut conditions.} In $K_k$ with weights $1/(k-1)$ a cut with $a$ sites on one side is crossed by the weight $a(k-a)/(k-1)\ge1$ for $1\le a\le k-1$. With weights $1/k$ and the star to the center, a cut with $a$ vertices on the side opposite to the center is crossed by the weight $a(k-a)/k+a/k=a(k+1-a)/k\ge1$ for $1\le a\le k$. A closed cycle through all sites (the triangle, the hull or the hexagon of Table~\ref{tab:cert}) is crossed at least twice by every cut that separates two sites, so that weights $\frac12$ suffice.

\emph{Mean widths.} For the regular simplex with unit edges we place the vertices at $e_i/\sqrt2$ in $\mathbb{R}^k$, and for a standard Gaussian vector $g$ the normalization of $W$ (a segment has its length as mean width) gives $W(K)=\sqrt{2\pi}\,\mathbb{E}\max_{x\in K}\langle g,x\rangle$, so that:
\begin{equation}
W(\text{simplex})=\sqrt\pi\;\mathbb{E}\max(g_1,\dots,g_k)\simeq\sqrt{2\pi\ln k}.
\label{eq:Wsimplex}
\end{equation}
This gives $W=1$, $1.5$, $1.8245$, $2.0613$, $2.7274$ and $5.7453$ for $k=2,3,4,5,10,1000$. For a 3-polytope $W=\sum_e\ell_e(\pi-\theta_e)/2\pi$ with $\theta_e$ the dihedral angles, so that the regular tetrahedron has $W=3-3\arccos(1/3)/\pi$ and the regular octahedron of its edge midpoints has $W=3\arccos(1/3)/\pi=1.1755$ (the two values add up to $3$).

\emph{Steiner trees.} The Steiner tree of three sites at unit distance is given by the star through the Fermat point, of length $\sqrt3$. That of the regular tetrahedron has two Steiner points and length $\sqrt3+1/\sqrt2=2.4392$, below the star from the center ($4R_4=2.4495$), and its ratio to $\Ac_S=2$ is $1.22$, within the bound $2(1-1/k)=3/2$ of the primal--dual method of Goemans and Williamson~\cite{GW1995}. The MST of the regular tetrahedron has length $3$, which is the bound $\frac32\Ac_S$ of Sec.~\ref{sm:proof}.

\section{Three sites and the exponent}\label{sm:three}

Three sites $a,b,c$ with weights $\frac12$ on the three edges give, for $n$ copies, the tensor $\mathrm{EPR}_{ab}^{\otimes n/2}\otimes\mathrm{EPR}_{bc}^{\otimes n/2}\otimes\mathrm{EPR}_{ac}^{\otimes n/2}$ (a Bell pair of dimension $2^{n/2}$ on each edge), which is the matrix multiplication tensor $\langle M,M,M\rangle$ with $M=2^{n/2}$. Its asymptotic subrank is $M^2$~\cite{Strassen1987} (Theorem~1 of Ref.~\cite{VranaChristandl2017} for the triangle), so that the triangle produces $\langle S\rangle$ \U. Eq.~\eqref{eq:calibration} of the Letter then gives $\delta_\phi(\{a,b,c\})\le\frac12(d_\phi(a,b)+d_\phi(b,c)+d_\phi(a,c))=P_\phi/2$ for every $\phi$. This bound appears in Sec.~5.1 of Ref.~\cite{OpenAI2026a} (24 November 2026), with the restriction of the triangle to a diagonal, and it is Lemma~3.9 of Ref.~\cite{Zhou2026}. Feng treats the unit triangle~\cite{Feng2026}: the three cut bounds and the cost $2$ of a single copy are derived in Sec.~1.6, and a restriction that reaches the cost $3/2$ per bit is given in Sec.~3.5. Section~3.5 also gives the bound $P/2$ on every triangle, and Sec.~3.7 shows that the probability of success of the restriction tends to zero.

We use Theorem~5 of Ref.~\cite{BryantTupper2026}, by which $\omega$ is the supremum of $P_\phi/\delta_\phi$ over the spectral points of three-party tensors. It is Eq.~\eqref{eq:strassen} of the Letter for the triangle with one Bell pair on each edge (the tensor $\langle2,2,2\rangle$, with $\log_2\tilde R=\omega$), whose price is $P_\phi$ while $\delta_\phi=1$, and it is also the case $a=b=c=1$ of Eq.~(23) in Lemma~4.17 of Ref.~\cite{Zhou2026}. The inequality $\omega\ge P_\phi/\delta_\phi$ is stated in Sec.~1.3 of Ref.~\cite{OpenAI2026c}. If $\omega=2$, every $\phi$ has $\delta_\phi\ge P_\phi/2$ and, with the previous bound, $\delta_\phi=P_\phi/2=\Ac_S$, while the supremum is $2$ if every $\phi$ has $\delta_\phi=P_\phi/2$, and Corollary~2 is proved. The bound $\delta_\phi\ge\frac49P_\phi=\frac89\Ac_S$ follows from $\omega\le9/4$~\cite{OpenAI2026d,Pass2026,Amanov2026,Dogan2026} \U. It also follows from the sharper bound $\delta\ge a_1+a_2+a_3-(a_1^{-1}+a_2^{-1}+a_3^{-1})^{-1}$ for sites at distances $a_i+a_j$, which is Proposition~8.1 of Ref.~\cite{OpenAI2026c} over algebraically closed fields. With the arithmetic--harmonic mean inequality it gives the bound $\frac89\Ac_S$ in Eq.~(11.6) there, which holds over every field, as Feng notes in Sec.~6.3 of Ref.~\cite{Feng2026}. Feng also relates $\omega$ to $P_\phi/\delta_\phi$ as above (Sec.~6.2) and draws the tripod beside the Euclidean triangle with the same distances (Fig.~6).

The claim $\omega=9/4$ (Theorem~1.1 of Ref.~\cite{OpenAI2026c}) makes it sharp \C. A spectral point that attains it is described in Sec.~1.3 of Ref.~\cite{OpenAI2026c} and by Zhou in Sec.~1.3 of Ref.~\cite{Zhou2026}: the tripod, in which three segments of unit length meet at a common point, their free ends are at pairwise distance $2$, and the binary diagonal on the ends, which is $\langle S\rangle$, costs $8/3$, so that $P=6$, $\Ac_S=3$ and $\delta=\frac83=\frac89\Ac_S$. With the shared bit at price one, the three Bell pairs of the tripod cost $\frac34$ each (Corollary~11.1 of Ref.~\cite{OpenAI2026c}).

The whole three-site region is given by Theorem~4.19 of Ref.~\cite{Zhou2026}, over every field \C. With $\delta_\phi(S)=1$ the Bell-pair prices $P_{ij}=d_\phi(i,j)$ that occur are those for which $J-2P$ is positive semidefinite ($J$ the matrix of ones) and $\sum_{i<j}P_{ij}\ge2$. On the equilateral line $P_{ij}=p$ the eigenvalues $3-4p$ and $2p$ of $J-2P$ allow $2/3\le p\le3/4$, so that the ratio $\delta_\phi/\Ac_S=2/3p$ takes every value between $8/9$ and $1$. Every Euclidean triangle has $W=P/2$ (Table~I of the Letter). The Euclidean price, which a quantum functional realizes on every triangle without (H)~\cite[Thm.~1(i)]{Rao2026}, thus attains the extremal action on three sites for any $\omega$.

\section{Four sites and more}\label{sm:four}

\emph{Known bounds.} Both bounds of Eq.~\eqref{eq:zhou} of the Letter are Eq.~(27) of Ref.~\cite{Zhou2026}. The upper one is Eq.~\eqref{eq:calibration} for the complete graph on $S$ with weights $1/(r-1)$, whose cuts have weight $a(r-a)/(r-1)\ge1$ (Sec.~\ref{sm:values}) \U. The lower one follows from the copositivity of $\delta_\phi(S)J-2P$ (Lemma~3.2 of Ref.~\cite{Zhou2026}) tested on the vector of ones, or directly from monotonicity for the complete graph on $S$. It rests on the bound $\log_2\tilde R\le n^2/4$ (over every field) for the tensor of the complete graph $K_n$ with a Bell pair on each of its edges, which was proved independently by Zhou with completely positive bounds~\cite{Zhou2026b} and by Khoruzhii (Theorem~3 of Ref.~\cite{Khoruzhii2026}, with a proof that is reported as checked in Lean and was developed with OpenAI Codex) \U. On a regular simplex with edge $d$ the bounds read $2(r-1)d/r\le\delta_\phi\le rd/2$, and the upper one is $\Ac_S$. For the regular tetrahedron $1.5\,d\le\delta_\phi\le2d$ is obtained.

\emph{The Euclidean point.} Under (H) the bit of the regular tetrahedron is priced at $1.8245$, which is $0.912\,\Ac_S$ \C. Silva compares $1.8245$ with the value $2$ of star networks and star metrics, and obtains it without (H): it is the limit of the mean storage cost of the bit for a quantum memory that each site accesses once, at random times (Secs.~1, 3, 5 and~6 and App.~C of Ref.~\cite{Silva2026}). We show that the Euclidean price satisfies both bounds of Eq.~\eqref{eq:zhou} for every finite set $S\subset\mathbb{R}^D$. The upper one is Proposition~1(b). For the lower one, Crofton's formula writes $d_{ij}$ as the measure of the hyperplanes that separate $i$ and $j$, a hyperplane that splits $S$ into $a$ and $r-a$ sites separates $a(r-a)\le r^2/4$ pairs, and only hyperplanes that meet the convex hull separate any, so that:
\begin{equation}
\sum_{i<j}d_{ij}\le\frac{r^2}4\,W(S),
\label{eq:croftonpairs}
\end{equation}
with equality for two clusters of $r/2$ sites. Hence the known inequalities do not contradict (H). A fifth site can lower the upper bound. If the four sites are the even vertices of a cube and a fifth site is placed at the odd vertex opposite one of them, at Euclidean distances, submodularity~\cite[Prop.~5.2]{OpenAI2026a} gives a price of at most $1.948\,d$, below $\Ac_S=2d$ (Sec.~3.1 of Ref.~\cite{Silva2026}) \C. This bound uses the prices of the bits shared with the fifth site, and it is not the action of a network that produces $\langle S\rangle$ alone. Submodularity can also lower the bound without any additional site. For the unit square and its center we find $\Ac_S=(3+\sqrt2)/2$ (\texttt{c5\_v6\_checks.py}), while the triangle bound and submodularity give a price of at most $2$~\cite[Sec.~14.4]{Grenfell2026} \C.

\emph{Quantum functionals.} We use the quantum functional $F_\theta$ with weights $\theta_x\ge0$ and $\sum_x\theta_x=1$~\cite{CVZ2023}, which gives $\log_2F_\theta(\mathrm{EPR}_{xy})=\theta_x+\theta_y$ and $\log_2F_\theta(\langle S\rangle)=\sum_{s\in S}\theta_s$, since the marginals of $\langle S\rangle$ at its sites are maximally mixed qubits (this additivity over the sites is noted in the introduction of Ref.~\cite{Rao2026}). The Bell-pair prices thus form a star metric with arms $\theta_x$, as in Sec.~3 of Ref.~\cite{Silva2026}, and a cut argument shows there that teleporting the bit from the center of such a star is optimal (Sec.~1). On this star metric we obtain $\Ac_S=\sum_{s\in S}\theta_s$, the price of the shared bit, from the ball bound with radii $\theta_s$ (Proposition~1(b)) and from the complete graph with weights $1/(|S|-1)$. The uniform weights $\theta_x=\frac14$ put the four sites at the vertices of a regular tetrahedron with edges $d=\frac12$. The shared bit then costs $1=2d=\Ac_S$ (no gap).

\emph{Non-crossing quantum functionals.} The same holds for the non-crossing upper quantum functionals~\cite{CVZ2023}, defined by a laminar family of bipartitions $b$ of the sites with weights $\theta_b\ge0$ and $\sum_b\theta_b=1$, which are spectral points by Theorem~6.8 of Ref.~\cite{VranaZuiddam2026}. A Bell pair costs the weight of the bipartitions that separate its ends (Corollary~6.15 of Ref.~\cite{VranaZuiddam2026}), which is a tree metric. The bit shared by $S$ costs the weight of the bipartitions that split $S$ (Ref.~\cite{Zhou2026}, after Proposition~4.23), and this weight equals $\Ac_S$. Every network that produces $\langle S\rangle$ crosses each of these bipartitions with a total weight of at least one. The bound is attained: for $|S|\ge3$ a cycle through the sites of $S$ in the order of the leaves of the tree, with weight $\frac12$ on each edge, crosses each of them exactly twice and the others not at all, so that no laminar family gives a gap (the script \texttt{c3\_v3\_checks.py} checks this on random families of four to seven sites).

\begin{table}[t]
\caption{\label{tab:dims}Alternating price functional on a closed triangulated $n$-manifold, with its limit under fat refinements of a Riemannian $M$, and on the boundary of a convex polytope. All entries are \U.}
\begin{ruledtabular}
\begin{tabular}{lll}
$n$ & $\Wc_K$ & limit\\
\hline
even & 0 & 0\\
3 & $\frac1{2\pi}\sum_e\ell_e\varepsilon_e$ (Regge) & $\frac1{4\pi}\int_MR$\\
odd & $V_1(K)$ & $c_n\int_M\mathcal{L}_{(n-1)/2}$\\
$\partial P^{n+1}$ & $\bigl(1-(-1)^n\bigr)V_1(P)$ & \\
\end{tabular}
\end{ruledtabular}
\end{table}

\emph{Flattening points and affine inequalities.} The rank of a tensor flattened across a bipartition of the sites is a spectral point. Across the balanced cut $\{a,b\}|\{c,d\}$ the Bell pairs $ac$, $ad$, $bc$, $bd$ have price $1$, the pairs $ab$ and $cd$ have price $0$, and the shared bit of the four sites has price $1$. In this degenerate metric the extremal action is $1$ (no gap). Each pair is crossed by two of the three balanced cuts, so that the average of the prices of the three flattening points is $2/3$ on every Bell pair and $1$ on the shared bit, as on a regular tetrahedron with $d=2/3$. This average is not a spectral point, because the price of a direct sum is not affine in the prices of its terms (the same failure is shown on a square in Sec.~1.1 of Ref.~\cite{OpenAI2026a} and Sec.~3.4 of Ref.~\cite{Feng2026}). We do not know whether some spectral point has these Bell-pair prices (for the average of two of the three flattening points there is none, by Sec.~1.1 of Ref.~\cite{OpenAI2026a} and Proposition~4.22 of Ref.~\cite{Zhou2026}, \C). Grenfell claims such a point for every tree metric, with a proof that rests on Refs.~\cite{OpenAI2026a,OpenAI2026c}, so that every $d$ of the window would occur~\cite[Thms.~1.1 and~1.3]{Grenfell2026} \C. The average satisfies, however, every inequality that is affine in the prices and holds at all spectral points, since such an inequality holds at each of the three flattening points \U. The bounds by asymptotic ranks and subranks are of this kind. So are the restrictions between networks with copies of the shared bit. For a network $N$ of Bell pairs on four sites, with weight $w_{ij}$ on the pair $ij$, the flattening points give:
\begin{equation}
\log_2\tilde R(N)\ge\max_{\text{balanced cuts}}w(\text{cut})\ge\frac23\sum_{i<j}w_{ij},
\label{eq:flat}
\end{equation}
and the average attains the lower bound of Eq.~\eqref{eq:zhou} with equality. Hence no affine inequality valid on the spectrum excludes equal Bell-pair prices $d$ between $1/2$ and $2/3$, since it holds at both ends. The average is the price of the geometric mean of the three flattening ranks, which is monotone under restriction, multiplicative and normalized. Any upper bound on $d$ below $2/3$ must thus use additivity under direct sums of different networks \U, while a spectral point with $d>1/2$ would show that the gap of the tetrahedron does not need (H). For the complete graph $K_4$ with one Bell pair on each edge, $\log_2\tilde R=4$. The lower bound is Eq.~\eqref{eq:flat} and the upper bound is that of Refs.~\cite{Zhou2026b,Khoruzhii2026} \U. This is the price $6\times\frac23$ of the average, and it is above the price $6\times\frac12=3$ of the uniform quantum functional and the Euclidean price $6/1.8245=3.29$ (all three prices are normalized to a shared bit of price one).

\emph{Growth.} The ratio $\Ac_S/W$ grows like $k/(2\sqrt{2\pi\ln k})$ on the regular simplex. It goes from $1.096$ at $k=4$ to $87.0$ at $k=1000$, and a larger ratio ($1.276$) is found for the midpoints of the edges of the tetrahedron than for its vertices, while an equilateral triangle with its center has a ratio of $1.052$.

\section{Alternating price functional}\label{sm:alt}

\emph{Known results.} Up to the sign $(-1)^{n-1}$, the coefficient $\kappa_e$ is Banchoff's curvature~\cite[Thm.~3]{Banchoff1967} of the section of $K$ normal to $e$~\cite{Schneider2017,Nelson2026}. Banchoff states that this curvature vanishes at every vertex of an embedded polyhedral manifold of odd dimension, which is (c) for the normal sections, but the lemma on which this rests is not proved there~\cite[Sec.~5]{Banchoff1967} (see also Ref.~\cite{Bloch2006}). Cheeger, M\"uller and Schrader write the curvatures through interior angles of even dimension and find, without an embedding, that on a piecewise flat manifold the curvatures of odd codimension are carried by the boundary alone~\cite[pp.~422--423]{CMS1984}, so that (c) is the case of codimension $n-1$ and (d) for odd $n$ follows from their boundary term (proof of (d) below). Part (b) is given by Eqs.~(6) and~(7) of Ref.~\cite{Silva2026}, where the example of the star and the relation between mean width and Regge curvature are attributed to a working preprint~\cite{SilvaQRT}. The limit of (e) for $n=3$ is stated in Sec.~2.2 of Ref.~\cite{Silva2026}, where it is also noted that $V_1$ serves only in three dimensions (where the hinges are edges). Silva also lets the Euclidean extension of the prices differ from one tetrahedron to the next, provided they agree on common faces (Sec.~4 of Ref.~\cite{Silva2026}), as we do with one Euclidean point per simplex. Each such point is scaled so that a segment has its length as width (Sec.~\ref{sm:conv}), and a face then has the same price in all the simplices that contain it, since its mean width depends only on its own lengths. The normalization $\delta_\phi=1$ on all sites is thus given up. The functional $\Wc_K$ is a sum of prices of different spectral points, each scaled in this way, and no single spectral point is claimed to price the triangulation at $\Wc_K$. Part (d) also follows from (a) and additivity. For $n=3$ Silva has computed $4.1226$ on the boundary of a regular 4-simplex (Sec.~6.1 and Eq.~(18) of Ref.~\cite{Silva2026}), which is the value $2V_1(P)$ of (d). For $n=3$, (a) and (d) are also contained in version~2 of Ref.~\cite{Silva2026} (29 December 2026), in the language of storage costs. There the alternating sum is written as the expected integral of the Euler characteristic of the level surfaces of the contact times (Proposition~4), which, for a linear height along a Gaussian random vector, is the Crofton form of (a). On the boundary of a 4-simplex, twice the cost of the bit shared by the five sites is obtained from it (Sec.~6.1), which is (d) for a simplex. In version~2 three of the places quoted here differ: the value $4.1226$ is Eq.~(20), Appendix~C has become Appendix~D, and the value $5$ of equal arms is not given. For a closed convex hypersurface $\Sigma$ of $\mathbb{R}^4$, Thrussell has shown that the price of a bit shared by the points of $\Sigma$, which is $V_1$ of the convex body bounded by $\Sigma$, equals $(1/8\pi)\int_\Sigma R\,dV$~\cite[Thm.~3.2 and Cor.~3.5]{Thrussell2026}. On the unit sphere $S^3$ both sides equal $3\pi/2$. In $\mathbb{R}^6$ the Gauss--Bonnet curvature takes the place of $R$ (Remark~3.6 there). We have checked that both identities agree, constants included, with (d) and (e) taken together for $n=3$ and $n=5$. Table~\ref{tab:dims} lists the values of Proposition~3.

\emph{External angles.} For a convex polytope $Q$ and a face $F$, the external angle $\gamma(F,Q)$ is the normalized solid angle of the normal cone of $Q$ at $F$, taken in the space normal to $F$ within the affine hull of $Q$, with $\gamma(Q,Q)=1$. The first intrinsic volume is given by $V_1(Q)=\sum_e\ell_e\gamma(e,Q)$ over the edges of $Q$, so that $V_1$ of a segment is its length and $V_1$ does not depend on the ambient dimension. We take an edge $e$ of a simplex $s$ and the unit vectors $u_v$ normal to $e$ that point from $e$ towards the other vertices $v$ of $s$. A point $x$ of the normal space lies in the normal cone if $\langle x,u_v\rangle\le0$ for all $v$, so that:
\begin{equation}
\gamma(e,s)=\Pr(X\le0),\qquad X\sim N(0,C_s),
\label{eq:orthant}
\end{equation}
with $C_s$ the correlation matrix $\langle u_v,u_w\rangle$ (an orthant probability). This gives $\gamma(e,s)=1$, $\frac12$ and $(\pi-\theta)/2\pi$ for $\dim s=1,2,3$, with $\theta$ the dihedral angle of the tetrahedron at $e$.

\emph{Proof of (a).} For a relatively open simplex the extension of $V_1$ by additivity is $V_1(\relint s)=\sum_{F\subseteq s}(-1)^{\dim s-\dim F}V_1(F)$. The Euler-type relation $\sum_{F\subseteq s}(-1)^{\dim F}V_1(F)=-V_1(s)$ holds for $V_1$, a translation-invariant valuation that is homogeneous of degree one and even~\cite{Sallee1968,McMullen1977}, and it turns this extension into $V_1(\relint s)=(-1)^{\dim s-1}V_1(s)$, as a segment ($-\ell=-\ell$) and a triangle ($-P+P/2=-P/2$) show. We sum over $K$ and obtain $V_1(K)=(-1)^{n-1}\Wc_K$. For odd $n$ this $V_1(K)$ is the Lipschitz--Killing curvature of Cheeger, M\"uller and Schrader that lives on the edges~\cite[Eqs.~(3.1) and~(3.9)]{CMS1984}, which Eq.~(21) of Ref.~\cite{Nelson2026} writes with an additional factor $(2\pi)^{(n-1)/2}$, and such alternating sums of external angles are identified with additive extensions by Schneider~\cite{Schneider2017}.

\emph{Proof of (b).} For $n=3$ the link of $e$ is a circle with $m$ vertices and $m$ edges, which correspond to the triangles and the tetrahedra that contain $e$, and we obtain:
\begin{equation}
\kappa_e=1-\frac m2+\sum_t\frac{\pi-\theta_t}{2\pi}=1-\frac1{2\pi}\sum_t\theta_t=\frac{\varepsilon_e}{2\pi}.
\label{eq:kappa3}
\end{equation}
For $n=2$ the edge lies in two triangles, and $\kappa_e=-1+2\cdot\frac12=0$.

\emph{Proof of (c).} Cheeger, M\"uller and Schrader obtain (c) from a formula of Cheeger~\cite{Cheeger1983} for the alternating sum of the external angles at a simplex (Eq.~(3.35) and p.~423 of Ref.~\cite{CMS1984}). This formula is derived by Budach from the angle-sum relations of Gram--Sommerville and McMullen for a single cell (Theorem~3.11 of Ref.~\cite{Budach1989}). In it the alternating sum is written as $1-\chi(L)/2$, with $L$ the link of the simplex, plus a sum over chains of larger simplices whose dimensions rise in even steps, and each term of this sum is a product of interior angles times $1-\chi/2$ for the link of the last simplex of the chain. At an edge of an even-dimensional $K$ these links are homology spheres of even dimension, with Euler characteristic $2$, and every term vanishes. In Lemma~\ref{lem:orthant} we state, for the link of $e$, the case in which only the first term remains. We give a short proof of it with Gaussian orthant probabilities. The link $L$ of $e$ is a triangulated sphere $S^{n-2}$ (a homology sphere if $K$ is not combinatorial), whose simplices $\tau$ correspond to the simplices $s=e*\tau\supsetneq e$ with $\dim s=\dim\tau+2$. By Eq.~\eqref{eq:orthant}, $\gamma(e,e*\tau)=g(\tau)$ is the orthant probability of the correlation matrix $C_\tau$ of the vertices of $\tau$, and these matrices are compatible with the faces of $L$, so that with $\gamma(e,e)=1$ the definition of $\kappa_e$ becomes:
\begin{equation}
\kappa_e=(-1)^{n-1}\Bigl[1-\sum_{\tau\in L}(-1)^{\dim\tau}g(\tau)\Bigr].
\label{eq:kappalink}
\end{equation}

\begin{lemma}[(cf.\ Theorem~3.11 of Ref.~\cite{Budach1989})]\label{lem:orthant}
Let $L$ be a finite pure simplicial complex of even dimension $m$ whose simplices $\sigma$ carry positive definite correlation matrices $C_\sigma$ on their vertices, compatible with faces, and let $g(\sigma)=\Pr(X\le0)$ for $X\sim N(0,C_\sigma)$. If the link of every simplex of dimension $i\ge1$ has the Euler characteristic of a sphere of dimension $m-i-1$ (zero for the maximal simplices), then $\sum_{\sigma\in L}(-1)^{\dim\sigma}g(\sigma)=\chi(L)/2$.
\end{lemma}

\emph{Proof.} Let $\mu(\sigma)=1-2g(\sigma)$, which is the probability that the coordinates of $X$ do not all have the same sign, since $X$ and $-X$ have the same law. We take a pattern of signs on the vertices of $\sigma'$, with $A$ the positive and $B$ the negative ones: the sum of $(-1)^{|\sigma|}$ over the faces $\emptyset\ne\sigma\subseteq\sigma'$ that lie neither in $A$ nor in $B$ is $-1+[A\ne\emptyset]+[B\ne\emptyset]$, which is one if both signs occur and zero otherwise. Expectations are taken, and the marginal of $N(0,C_{\sigma'})$ on a face $\sigma$ is $N(0,C_\sigma)$, so that:
\begin{equation}
\mu(\sigma')=-\sum_{\emptyset\ne\sigma\subseteq\sigma'}(-1)^{\dim\sigma}\mu(\sigma).
\label{eq:mu}
\end{equation}
This relation is multiplied by $(-1)^{\dim\sigma'}$ and summed over $\sigma'\in L$. For $\dim\sigma=i\ge1$ the hypothesis gives $\sum_{\sigma'\supseteq\sigma}(-1)^{\dim\sigma'}=(-1)^i\bigl(1-\chi(\mathrm{lk}\,\sigma)\bigr)=(-1)^m$, and $\mu$ vanishes at the vertices. The sum $M=\sum_\sigma(-1)^{\dim\sigma}\mu(\sigma)$ is thus found to satisfy $M=-(-1)^mM$, so that $M=0$ for even $m$ and $\sum_\sigma(-1)^{\dim\sigma}g(\sigma)=(\chi(L)-M)/2=\chi(L)/2$. $\square$

For even $n$ the link $L$ has the even dimension $m=n-2$ and $\chi(L)=2$, and the links of its simplices satisfy the hypothesis because they are links in $K$ of the simplices $e*\sigma$ and thus homology spheres of dimension $m-\dim\sigma-1$. Lemma~\ref{lem:orthant} and Eq.~\eqref{eq:kappalink} give $\kappa_e=0$ at every edge \U. No embedding is used. The cone angles of $L$ around its simplices of codimension two do not enter either, although they carry the curvature of $K$ at the simplices of dimension $n-2$ that contain $e$ (for $n=4$ the vertices of $L$ and the triangles of $K$). For a single simplex Eq.~\eqref{eq:mu} is the classical reduction of orthant probabilities in an odd number of variables to fewer ones. It is also Budach's relation (1.8.2)~\cite{Budach1989}, dual to Sommerville's relation. The script \texttt{c2\_v2\_checks.py} checks Lemma~\ref{lem:orthant} with orthant probabilities computed independently of Eq.~\eqref{eq:mu}, on spheres and surfaces with correlations that no global set of vectors realizes (Sec.~\ref{sm:scripts}).

\emph{Star prices.} With the quantum functional $F_\theta$ the shared bit of a simplex $s$ costs $\sum_{v\in s}\theta_v$ (Sec.~\ref{sm:four}). The coefficient of $\theta_v$ in $\Wc_K$ is $\sum_{s\ni v,\,\dim s\ge1}(-1)^{n-\dim s}=(-1)^{n-1}\chi(\mathrm{lk}\,v)$, and since the link of a vertex is a sphere $S^{n-1}$, we find $\Wc_K=2\sum_v\theta_v$ for odd $n$ and $\Wc_K=0$ for even $n$, whatever the lengths, so that the star prices carry no curvature. For $n=3$ this count is made in the proof of Theorem~1 of Ref.~\cite{Silva2026}. With equal arms and unit edges the value $5$ is obtained on the boundary of a regular 4-simplex (Sec.~6.1 of that reference).

\emph{Proof of (d).} For odd $n$ the statement also follows from the boundary term on p.~423 of Ref.~\cite{CMS1984}, applied to $P$ itself, since each edge then carries $\gamma(e,P)=\kappa_e/2$. The boundary $\partial P$ of a convex $(n+1)$-polytope, triangulated in any way, is the disjoint union of the relative interiors of its simplices, and $P$ is the union of $\partial P$ and $\relint P$. Additivity and the relation above give $V_1(\partial P)=V_1(P)-(-1)^nV_1(P)$, and (a) gives $\Wc_{\partial P}=(-1)^{n-1}\bigl(1-(-1)^n\bigr)V_1(P)=\bigl(1-(-1)^n\bigr)V_1(P)$. It is checked by the script \texttt{c2\_v2\_checks.py} on random simplex boundaries for $n=2$ to $5$.

\emph{Proof of (e).} For a closed Riemannian $n$-manifold the intrinsic volumes are given by Weyl's tube formula as integrals of Lipschitz--Killing curvatures~\cite{Weyl1939}. For odd $n$ this gives $V_1(M)=c_n\int_M\mathcal{L}_{(n-1)/2}$ with the Lovelock density~\cite{Lovelock1971}. For a piecewise flat space, Cheeger, M\"uller and Schrader define the Lipschitz--Killing curvature of codimension $j$ as a sum over the faces of that codimension, in which each face enters with its volume times an alternating sum of external angles of its normal section~\cite[Eqs.~(3.1) and~(3.9)]{CMS1984}, and Eq.~(21) of Ref.~\cite{Nelson2026} is this definition with an additional factor $(2\pi)^{j/2}$. These curvatures converge as measures to the smooth ones for the piecewise flat spaces given by smooth triangulations of $M$, with the geodesic distances as edge lengths, as the mesh tends to zero with fatness bounded away from zero (Theorem~5.1 of Ref.~\cite{CMS1984}). The theorem is stated as Theorem~1.5 of Ref.~\cite{Saucan2011}. For $j=n-1$ the faces are the edges and the alternating sum is $\kappa_e$. The total is $V_1(K)$ by part (a). Part (e) follows, with the constant fixed below.

The constants are fixed on round spheres, with $V_k(S^n)=2\binom{n+1}{k}\omega_{n+1}/\omega_{n+1-k}$ for even $n-k$ and $\omega_j$ the volume of the unit $j$-ball. The unit $S^3$ has $V_1=3\pi$, $R=6$ and volume $2\pi^2$, so that $c_3=1/4\pi$, in agreement with Regge's limit $\sum_e\ell_e\varepsilon_e\to\frac12\int R$, and the unit $S^5$ has $V_1=15\pi/4$, $\mathcal{L}_2=R^2-4|\mathrm{Ric}|^2+|\mathrm{Riem}|^2=120$ and volume $\pi^3$, so that $c_5=1/32\pi^2$. Part (d) checks the normalization of the limit: for polytopes inscribed in the unit ball $B^{n+1}$ and odd $n$, $\Wc_{\partial P}=2V_1(P)$ tends to $2V_1(B^{n+1})=V_1(S^n)$, which is $3\pi$ for $n=3$ and $15\pi/4$ for $n=5$.

\emph{Degree and the Regge action in $n$ dimensions.} Under a dilation of all lengths by a factor $c$ every Euclidean price is multiplied by $c$ (Theorem~1.1 of Ref.~\cite{OpenAI2026a}) and the four-dimensional Regge action $\sum_tA_t\varepsilon_t$ by $c^2$. A function that is homogeneous of degree one and of degree two vanishes, and the Regge action does not vanish identically: with all edges of length one it equals $\frac{\sqrt3}{4}\bigl(2\pi N_2-10N_4\arccos\frac14\bigr)$ for $N_2$ triangles and $N_4$ four-simplices, which is not zero because $\arccos(1/4)/\pi$ is irrational (on the boundary of the regular 5-simplex it is $20.17$, \texttt{c5\_v6\_checks.py}). Hence no linear combination of mean widths of simplices with constant coefficients equals the Regge action on all metrics of a four-dimensional triangulation \U. Only the degree is used. Nothing is said on nonlinear functions of prices or on prices of other tensors, but a price of degree two is excluded in a geometry invariant under translations, since $4\,d(0,x)=d(0,2x)\le d(0,x)+d(x,2x)=2\,d(0,x)$ makes every Bell pair free, and every shared bit is then free by Eq.~\eqref{eq:calibration} of the Letter \U. With $V_{n-2}$ in place of $V_1$, we repeat the computation of (a) and (b) and obtain $V_{n-2}(\relint s)=(-1)^{\dim s-n}V_{n-2}(s)$ and the curvature $\varepsilon_h/2\pi$ at each face $h$ of dimension $n-2$, whose link is a circle. Hence the Regge action is $\sum_h\mathrm{vol}(h)\,\varepsilon_h=2\pi V_{n-2}(K)$ in every dimension, which is the Lipschitz--Killing curvature of codimension two of Ref.~\cite{CMS1984} in the normalization of Eq.~(21) of Ref.~\cite{Nelson2026}. The identity of the Regge action with $2\pi V_{n-2}(K)$ is Theorem~5.1 of Ref.~\cite{SilvaQRT}, where the difference of degree between prices and $V_{n-2}$ is also noted (Sec.~5.3).

\section{Scripts and Lean statements}\label{sm:scripts}

The scripts are written in Python~3 with NumPy and SciPy, and each one writes a log from which the numbers quoted here are taken.
{\raggedright
\begin{itemize}\setlength{\itemsep}{0pt}\setlength{\parsep}{0pt}
\item \texttt{c1\_table\_values.py}: primal networks, cut conditions, ball certificates, mean widths and Steiner trees of Table~I (Sec.~\ref{sm:values}); all checks pass in one second.
\item \texttt{c2\_v2\_checks.py}: relays that do not lower the action, the MST as the extremal LOCC action and the factor $2(1-1/k)$, the bounds of Eq.~\eqref{eq:zhou} with the Euclidean price and the tripod, Lemma~\ref{lem:orthant}, star prices, Proposition~3(d) for $n=2$ to $5$, and the constants $c_3$ and $c_5$.
\item \texttt{c3\_v3\_checks.py}: the flattening ranks of the shared bit, of each Bell pair and of the network $K_4$ across the balanced cuts, the average price $2/3$ with the equality in the lower bound of Eq.~\eqref{eq:zhou}, a direct sum on which the average is not additive, and the equality of price and extremal action for the non-crossing quantum functionals on random laminar families of four to seven sites (Sec.~\ref{sm:four}); all checks pass in a few seconds.
\item \texttt{c4\_v4\_checks.py}: Proposition~1(b) and complementary slackness on random metrics, the Crofton packing, the criterion for $W(S)=\Ac_S$ (convex polygons, tetrahedron) and the dual certificate of the MST under LOCC (Sec.~\ref{sm:proof}).
\item \texttt{c5\_v6\_checks.py}: the extremal action against half the shortest tour (Held--Karp), the square with its center, $W<\Ac_S$ on random tetrahedra, the weight one at every site of extremal networks, and the Regge action of the boundary of the 5-simplex (Secs.~\ref{sm:proof}, \ref{sm:four} and~\ref{sm:alt}); all checks pass in a few seconds.
\item \texttt{t1\_least\_action.py}, \texttt{t3\_schlafli.py}, \texttt{t4\_lipschitz\_killing.py}, \texttt{t6b\_local\_curvature.py}: linear programs with ball and Crofton bounds, Silva's identity and the deficits on $\partial\Delta^4$, the alternating functional for $n=2,3,4$, and $\kappa_e$ on deformed simplex boundaries, $n=2$ to $6$.
\end{itemize}
}

{\raggedright\emph{Lean statements.} The statements quoted in the Letter are those of the directory \texttt{lean} of the repository \href{https://github.com/openai/math}{\nolinkurl{github.com/openai/math}} at commit \texttt{0364b3e06d1c3b\allowbreak 91010358658966\allowbreak a9ae79491f15} (26 December 2026, 23:10 UTC$-$8, that is, 27 December, 07:10 UTC). The toolchain is \texttt{leanprover/lean4:v4.34.1}. For (H), the theorem \texttt{prime\_flats} (\texttt{OAI/\allowbreak Hierarchy/\allowbreak PrimeFlats.lean}) and \texttt{UnboundedPrimeFieldFlats.all\_dimensions} (\texttt{PaperBounds.lean}, same folder) give a spectral flat over every field in every finite dimension. Its prices are made translation invariant, jointly convex and homogeneous by \texttt{homogeneousFlat\_of\_flat} (\texttt{Homogenization.lean}), and \texttt{HomogeneousFlat.diagonal\_eq\_meanWidth} (\texttt{BallWidth.lean}) states that the binary diagonal on a finite set costs its Gaussian mean width, normalized to give a segment its length. In each placement of the sites these prices are those of a normalized spectral point (the field \texttt{normalized} of \texttt{SpectralPlacementPrices}). For $\omega=9/4$, the statement \texttt{square\_exponent} of \texttt{ComparatorChallenges/\allowbreak MatrixExponent.lean} is proved, with the same name, in \texttt{OAI/\allowbreak LinearAlgebra/\allowbreak SpectralBooks/\allowbreak ExactExponent.lean}. We have read these statements and the definitions that they use. We have not compiled the proofs. We quote Ref.~\cite{OpenAI2026a} from its version of 24 November 2026. A community-maintained revision of 10 December 2026, at \href{https://mathcommunity.github.io/oai-math-revised}{\nolinkurl{mathcommunity.github.io/oai-math-revised}}, adds references to the theory of diversities.\par}

\def\bibsection{\section*{References cited only in the Supplemental Material}}

\end{document}